\ifdefined\XeTeXversion
 \DeclareFontFamily{TU}{ptm}{}
 \DeclareFontShape{TU}{ptm}{m}{n}{<->"[texgyretermes-regular.otf]:mapping=tex-text"}{}
 \DeclareFontShape{TU}{ptm}{m}{it}{<->"[texgyretermes-italic.otf]:mapping=tex-text"}{}
 \DeclareFontShape{TU}{ptm}{bx}{n}{<->"[texgyretermes-bold.otf]:mapping=tex-text"}{}
 \DeclareFontShape{TU}{ptm}{b}{n}{<->ssub*ptm/bx/n}{}
 \DeclareFontShape{TU}{ptm}{bx}{it}{<->"[texgyretermes-bolditalic.otf]:mapping=tex-text"}{}
 \DeclareFontShape{TU}{ptm}{b}{it}{<->ssub*ptm/bx/it}{}
 \DeclareFontShape{TU}{ptm}{m}{sc}{<->"[texgyretermes-regular.otf]:mapping=tex-text;+smcp"}{}
 \DeclareFontShape{TU}{ptm}{m}{sl}{<->ssub*ptm/m/it}{}
\fi
\documentclass[10pt,letterpaper,journal]{IEEEtran}
\usepackage{amsmath,graphicx,booktabs,cite,balance,xcolor,lmodern}
\normalfont
\usepackage[unicode,bookmarksnumbered,bookmarksopen,bookmarksopenlevel=1]{hyperref}
\newcommand{\PaperByline}{Shinan~Liu\textsuperscript{*}, Xing~Wan, Ruibing~Huang, Tianyu~Ni, and Qing~Ling\textsuperscript{*}%
  \thanks{All authors are affiliated with FANSAI INTELLIGENT TECH LIMITED, Hong~Kong,~China. The company provided R\&D funding as well as CPU and GPU computing resources.}%
  \thanks{\textsuperscript{*}\,\emph{Corresponding authors:} Shinan~Liu (\href{mailto:liushinan1998@hotmail.com}{\nolinkurl{liushinan1998@hotmail.com}}) and Qing~Ling (\href{mailto:harrison.ling@fscity.art}{\nolinkurl{harrison.ling@fscity.art}}).}}
\newcommand{\PDFByline}{Shinan Liu, Xing Wan, Ruibing Huang, Tianyu Ni, Qing Ling}

\definecolor{ink}{HTML}{192F42}
\definecolor{teal}{HTML}{07645F}
\hypersetup{pdftitle={Separating Singer Initialization from Voice Matching in Few-Shot Singing Voice Conversion},pdfauthor={\PDFByline},colorlinks=true,
    citecolor=teal,linkcolor=teal,urlcolor=teal,pdfdisplaydoctitle=true}
\graphicspath{{figures/}}

\newcommand{\appfig}[1]{Fig.~\ref{fig:#1}}
\newcommand{\apptab}[1]{Table~\ref{tab:#1}}
\newcommand{\appsec}[1]{Section~\ref{#1}}
\AtBeginDvi{}
\begin{document}
\title{Separating Singer Initialization from Voice Matching in Few-Shot Singing Voice Conversion}
\author{\PaperByline}
\markboth{PREPRINT, DECEMBER 2026}{SINGER INITIALIZATION AND VOICE MATCHING}
\IEEEaftertitletext{\vspace{-22pt}}
\maketitle
\raggedbottom
\begin{abstract}
In few-shot singing voice conversion, how much does matching voices add to the benefit of starting from a model trained on another singer? We studied 137 target singers using RVC v2. With 30 seconds of target vocals, adaptation from the closest available donor outscored generic initialization on SingMOS-Pro for 87 of 96 bank singers. It surpassed 200 epochs of training on the target's full collection for only 22. To isolate the effect of pairing, we adapted each of six eligible donors to each of 24 targets. Relative to generic initialization, the expected gain was 0.110 points under uniform sampling and 0.119 when donors were weighted by how often retrieval selected them. With those frequencies fixed, assigning each target its closest donor changed mean SingMOS-Pro by less than 0.001 points (descriptive 95\% interval $-0.034$ to $0.036$) but increased mean similarity on the retrieval encoder. Among 75 bank singers outside this experiment, a speech-trained PESQ estimator favored generic adaptation over full training for 67 singers, compared with four for SingMOS-Pro. For 41 singers outside the bank, we used the closest voice to identify a donor group. After five updates, the group's best model on development recordings outscored the closest voice by 0.216 SingMOS-Pro points on average.
\end{abstract}

\section{Introduction}
A singing voice converter reproduces a recorded performance in a target singer's voice. Given only a few excerpts from a new singer, we can adapt a model trained on another singer, the \emph{donor}. Our initial intuition was to choose the donor whose voice most resembled the target's.

Consider two singers who each supplied three ten-second excerpts from different songs. For T21 the closest of six donors gave the highest predicted singing quality after adaptation, whereas for T03 it came last. Even a strong average result would leave open whether matching helped. A few good models might simply be chosen often.

We therefore tested the pairing itself in Retrieval-based Voice Conversion (RVC). Adapting all six eligible models to each of 24 singers let us vary who received each donor while keeping its frequency of use fixed. The mean singing score barely changed.

\begin{figure}[!t]
\centering\includegraphics[width=\linewidth]{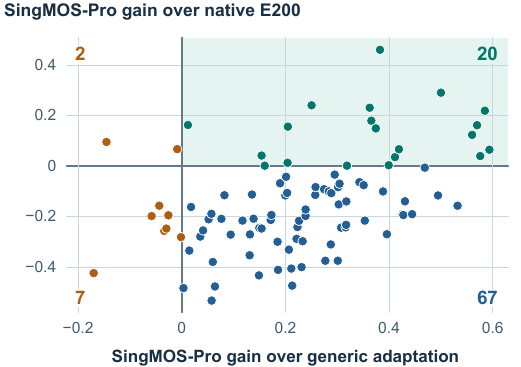}
\caption{The same 30-second run compared with generic adaptation (horizontal) and full training on the target for 200 epochs (vertical). Each point is a singer. Numbers count singers in each quadrant.}
\label{m:both}
\end{figure}

The practical value of a short run also depends on what the singer can supply. With 30 seconds we can adapt generic pretrained weights or a donor model. With a full collection we can train on the target alone. Of the 96 singers in Fig.~\ref{m:both}, 67 fall in the lower right quadrant, where the nearest donor improved on generic adaptation but fell short of full training. For 20 singers it beat both alternatives.

For very short runs we tested a way to use vocal resemblance without committing to the closest model. We let the nearest voice identify a donor group, then chose within it by conversion quality on development recordings. In a separate experiment we exchanged network components to locate the benefit of starting from a singer.

A speech quality predictor often reversed the ranking of the short runs. We examined this disagreement on identical samples by varying the scoring window, spectral balance and amplitude envelope.

\section{Related work}
\subsection{Adapting a singing voice}
Early work represented a new singer as a point in an eigenvoice space and estimated that point from a small sample \cite{doi2013singing}. Recent singing converters adapt acoustic or waveform models to individual singers \cite{ning2023whisper,yamamoto2023t13}, train with recordings from several singers \cite{zhou2023dspgan}, or adjust a speaker embedding to bridge the gap between speech and song \cite{liu2025bridging}. In the setting we study, a service has already fitted a separate model to each of many singers and can reuse any one of them for the next target.

\subsection{Retrieval before training}
Speech synthesis provides precedents for using nearest neighbors and clusters in speaker adaptation \cite{mohammadi2013hybrid}, initializing a speaker representation \cite{lee2022initialization} and selecting a model from a speaker library \cite{chen2020personalized}. RVC training software accepts saved model weights \cite{comfytrainer}. In transfer across tasks, a representation of the task helps select a source model \cite{achille2019task2vec}. Singer embeddings offer an inexpensive analogue, but their cosine measures resemblance between recordings. For model selection we need to know how well that resemblance predicts performance after adaptation.

An RVC feature index serves a different purpose. It retrieves local representations while converting each input, a use of neighbors also explored in frame-based voice conversion \cite{baas2023knn}. We set the index rate to zero in the principal experiments. A separate comparison in \apptab{feature-mix} holds the adapted weights fixed and changes the index.

\subsection{Measuring the outcome}
Listeners can rank converted vocals differently for naturalness and identity \cite{huang2023svcc,violeta2025}. We use automatic measurements throughout, comparing a predictor trained on ratings of singing \cite{tang2026singmospro} with a speech model that estimates a reference-based quality measure \cite{kumar2023squim}. Identity evaluation raises a similar concern when an encoder trained on speech encounters synthetic singing \cite{chen2026timbretrace}.

\section{Recordings, models and scores}
\subsection{Singer cohorts}
We counted 137 distinct targets by catalog identity, comprising 96 bank singers (N) and 41 additional singers (X). The 24 recipients in the complete donor experiment (T) include 21 from N and three from X. The other 75 in N form a separate group for comparing quality rankings (Table~\ref{m:scope}).

\begin{table}[!t]
\centering\small
\caption{Overlapping target cohorts and input counts before exclusions.}
\label{m:scope}
\setlength{\tabcolsep}{3.2pt}
\begin{tabular}{@{}lp{99pt}rr@{}}\toprule
Set & Comparison & Singers & Inputs\\\midrule
Bank N & Short and full training & 96 & 30\\
Outside X & Early adaptation & 41 & 4\\
Controlled T & Every eligible donor & 24 & 4\\
N excluding T & Two quality predictors & 75 & 21\\
Within N & Early adaptation & 70 & 5\\\bottomrule
\end{tabular}
\end{table}

We indexed vocal stems from a restricted research collection by recording, work and singer after separation with HT Demucs (\texttt{htdemucs\_ft}) \cite{demucs}. A \emph{support} excerpt supplies audio for adaptation and a \emph{reference} represents the target for scoring. We convert the same source performance, or \emph{query}, under each condition.

For N, training recordings lasted a median 33.2 minutes per singer, including silence. We used 20 development recordings from 13 performers and 30 validation recordings from 17 others. For T, full training used seven to ten songs per singer (30.13--41.24 minutes including silence). Support comprised seconds 45--55 from each of three training songs. A 20-second reference came from a work excluded from both training routes. The four 40-second queries comprised one English, one Japanese and two Mandarin recordings. None shared a catalog work identifier with the 72 support excerpts. Alternate releases or residual backing vocals could still introduce overlap.

\subsection{Training and conversion}
We used the pitch-conditioned, 48-kHz RVC v2 generator \cite{rvc}, which combines a conditional flow and a waveform decoder with adversarial training \cite{kim2021vits,kong2020}. Its inputs include pitch, 768-dimensional content features and a 256-dimensional speaker embedding. The discriminator affects generator training through the adversarial and feature-matching losses. Only the generator runs at inference.

The generic start G uses the pretrained generator and discriminator and the first row of the pretrained speaker table. Training this pair on one singer's full collection yields a native model, whose state at epoch 200 we denote by E200. For a singer start we load a donor's E200 weights and reset the optimizers. Both networks update throughout adaptation. We write H for the nearest start in the bank comparison and M for the nearest donor in an assignment experiment.

Short runs on T used an NVIDIA L4, single precision, batches of eight and AdamW \cite{loshchilov2019adamw} with $\beta=(0.8,0.99)$ and $\epsilon=10^{-9}$. After $u$ successful generator and discriminator update pairs, the next learning rate was
\begin{equation}
 \eta_{u+1}=10^{-4}(0.999875)^{u/B_t},
\end{equation}
where $B_t$ is the number of batches in one 30-second epoch for target $t$. Twenty epochs on the short excerpts gave 40, 60 or 80 update pairs for 9, 7 and 8 targets, respectively. A comparison between starts used the same target features, seeds (831101 and 831102) and update count. We checked initial tensor digests and retained one complete endpoint per run.

Conversion used RMVPE pitch extraction \cite{wei}, protection 0.33, RMS mix rate 1 and seed 831101. The controlled evaluation normalized dry vocals to $-23$ LUFS with a $-1$ dB true-peak cap. We retained the original sample conversion and gain settings of each study when adding a second score.

\subsection{Quality and identity}
Our primary measure of quality, $Q$, is the SingMOS-Pro prediction on unpadded ten-second windows of 16-kHz audio in the singing domain. TorchAudio SQUIM Objective \cite{kumar2023squim,torchaudiosquim} estimates wideband PESQ ($P$) directly from the waveform. Its training data include noisy and enhanced speech from LibriVox audiobooks \cite{reddy2020dns,kumar2023squim}. We divide the resampled vocal into four-second windows, retaining segments of at least a second with root mean square amplitude at least 0.001. We require two or more valid windows covering at least half the vocal and weight scores by duration. We report each score in its own units, with higher values preferred.

We measure target similarity $S$ by the cosine between the converted vocal and the target reference under a singer encoder trained with Bootstrap Your Own Latent (BYOL) \cite{torres}. Because the same encoder guides search, we also assess identity with a speech verification encoder, ECAPA-TDNN \cite{ecapa}. Strict screening can exclude a reference containing a low-energy window, so we give the eligible count for each comparison.

\subsection{Donor eligibility and search}
N and T share a shortlist fixed in an earlier experiment. Each of two recorded sex groups originally contained 20 singers. We retained four participants from an exploratory pairing study in each group and added the first two of the remaining 16 in a seeded hash order. All twelve models had reached epoch 200. Within-group search gave each T recipient six candidates. Eleven N recipients belonged to the shortlist and had five after self-exclusion.

We used three training songs per profile, with one minute per song for donors and ten seconds for targets. We split each excerpt into nonoverlapping four-second windows, including the final two seconds of a ten-second excerpt. We discarded windows with root mean square amplitude below 0.001 and required two eligible windows per target excerpt. We normalized each BYOL vector to unit length, averaged eligible vectors equally and normalized the mean. The donor with the largest cosine won. Section~\ref{a-frozen} gives the recording checks and cohort construction.

\subsection{Paired analysis}
We subtract scores for the same target, query and seed, average over seeds and eligible recordings, then weight targets equally. Each target's native output serves both short-run seeds. We count strict improvements before rounding, retaining a paired zero whenever two rules choose the same model.

Two planned contrasts on $Q$ in T compare the nearest start with the generic start and with one fixed reassignment. We use Bonferroni-adjusted 97.5\% percentile intervals for these two contrasts. The complete matrix analysis uses descriptive 95\% intervals. For T we resample recipients within each block, fixing the queries and seed averages. In the bank comparisons we also resample source performers independently, carrying their recordings together (Sections~\ref{app:protocol-a} and~\ref{app:sensitivity}).

\section{Short adaptation and full training}
\subsection{Two baselines for a 30-second fit}
For each bank singer we gave H and G the same three excerpts and trained for 20 epochs with two seeds. We converted 30 recordings by 17 performers at zero pitch shift with feature retrieval off. Excluding four self-performances left 2,876 pairs. In 20,000 crossed resamples, H gained 0.2307 over G in $Q$ (95\% interval $[0.1454,0.3118]$), with a change of $-0.0086$ $[-0.0226,0.0044]$ in $S$.

A singer with enough material for full training faces a different choice. The nearest start averaged 3.452 in $Q$, above G at 3.221 but below native E200 at 3.596. Only 14 of 96 singers gained on both $Q$ and $S$ over E200. The shortfall in $Q$ grew when we selected a native checkpoint on separate performances (Table~\ref{m:alternatives}), maximizing mean development $Q$ over 22 epochs and breaking ties by $S$, then by the earlier epoch.

\begin{table}[!t]
\centering\small
\caption{Nearest singer start at 30 seconds minus each alternative. Each singer contributes one mean over eligible validation recordings.}
\label{m:alternatives}
\setlength{\tabcolsep}{3.2pt}
\begin{tabular}{@{}lrrr@{}}\toprule
Alternative & $\Delta Q$ & 95\% interval & Higher $Q$\\\midrule
Generic, 30 s & $+.231$ & $[+.145,+.312]$ & 87/96\\
Native E200 & $-.144$ & $[-.191,-.101]$ & 22/96\\
Native E500 & $-.152$ & $[-.200,-.107]$ & 18/96\\
Native selected & $-.225$ & $[-.272,-.182]$ & 12/96\\\bottomrule
\end{tabular}
\end{table}

The gain over G persisted after excluding nine recordings used in earlier training pools, calibration or evaluation and performances by recipients and donors (0.225 on 1,989 pairs). It was 0.240 among 54 recipients outside T, the duration study and the donor shortlist.

\begin{figure*}[!t]
\centering\includegraphics[width=\textwidth]{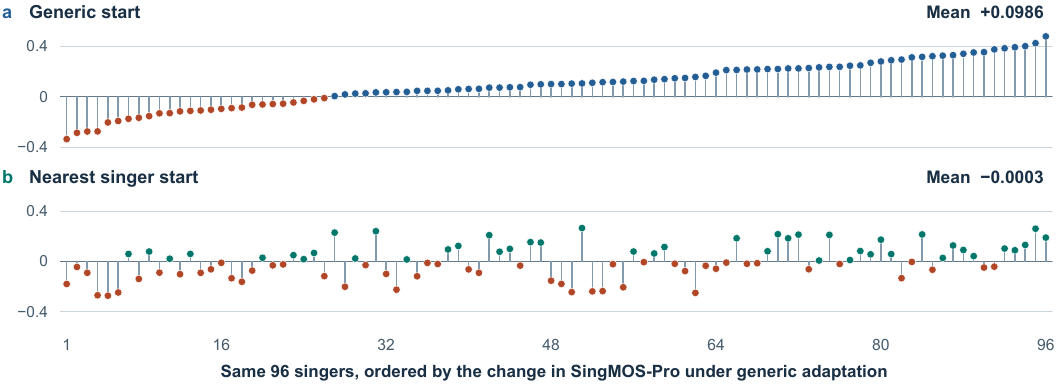}
\caption{Change in SingMOS-Pro when the same three works supply 180 seconds in place of 30. Both runs stop at 20 local epochs. Each position is one singer. The order in (a) is reused in (b). The additional audio and updates raised the score for 70 singers from the generic state and 45 from the singer state.}
\label{m:audio}
\end{figure*}

\subsection{Longer excerpts and additional updates}
Longer excerpts increase the number of updates per epoch. We expanded each ten-second excerpt to one minute from the same work, keeping the donor chosen at 30 seconds. We scored the longer run at the short run's update count and again at epoch 20. Excluding donor and target performances left 2,853 pairs.

At equal updates, the longer excerpts reduced $Q$ by similar amounts for H (0.0320) and G (0.0361). The gap between starts narrowed during the additional updates, when G gained 0.1343 and H gained 0.0315. The corresponding change in the advantage of H was $-0.1028$ points $[-0.1354,-0.0709]$ in 30,000 crossed resamples (\apptab{matched96}).

Fig.~\ref{m:audio} shows the combined effect of more data and more updates on all 2,876 validation pairs. At epoch 20, extending the excerpts raised mean $Q$ by 0.0986 for G but changed it by just $-0.0003$ for H. The small mean for H spans individual changes from $-0.271$ to $+0.265$. Thirty-seven singers gained under both starts. Section~\ref{a-all96} identifies the per-singer score file.

For the 75 newly executed singer starts, 30 seconds represented a median 1.52\% of the duration of the separated training stems. Successful update pairs amounted to 0.49\% of the recorded native E200 batch attempts, a counter that includes skipped updates. Saving checkpoints took 71.4\% of the measured fitting time. The median of 140.9 seconds includes uploads and excludes preprocessing, queueing, inference and the cost of training the original bank.
\section{The value of assigning the closest voice}
\label{m:assign}
\subsection{A comparison at fixed donor frequencies}
Comparing the nearest donor with generic weights changes both the model and the pairing. We wanted to know whether the same trained models would work as well if they went to different singers. We fitted every eligible target--donor combination in T, with 12 recipients and six donors in each block and no singer in both roles.

Let $Y_t(d)$ denote the score for recipient $t$ initialized from donor $d$, averaged over four performances and two seeds. All starts for $t$ receive the same number of updates. We first compared the donor with the largest support cosine, $M(t)$, with a single reassignment $R$. We permuted the labels in $M$ within each block so that every recipient changed donors but each donor served the same number of recipients. This made every pair less similar on the measure used for retrieval. Mean support cosine fell from 0.843 to 0.755 across the 24 recipients.

The difference from generic initialization can then be written as
\begin{equation}
 \overline{Y(M)-Y(G)}
 =\overline{Y(R)-Y(G)}+\overline{Y(M)-Y(R)}.
 \label{eq:decomposition}
\end{equation}
The bars average over the same recipients. The first term measures the gain when we use the donors selected by cosine but assign them according to R. The second measures what we gain by restoring the closest pairings. To see what cancels, write within each block
\begin{equation}
 Y_t(d)=\mu+\alpha_t+\beta_d+\gamma_{td},
\end{equation}
where the row and column effects are deviations from the grand mean and $\gamma$ is the residual after double centering. Pairing by recipient cancels $\alpha_t$. With equal recipient weights, preserving the donor counts also cancels the sum of $\beta_d$, leaving only the difference in how the two assignments sample the interactions $\gamma_{td}$.

\begin{figure*}[!t]
\centering\includegraphics[width=\textwidth]{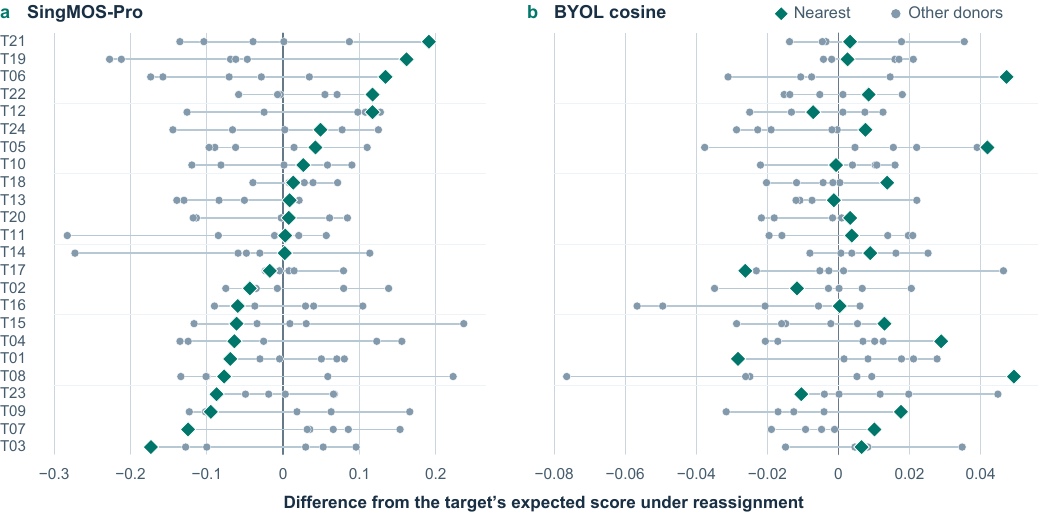}
\caption{The six starts for each of the 24 recipients. Zero is the recipient's expected score after reallocating the observed donor labels within the block. Each point averages four inputs and two seeds. The rows follow the nearest donor's advantage in SingMOS-Pro. The same order in the right panel shows how the identity score can move independently of the singing score.}
\label{m:six}
\end{figure*}

Reassigning every donor left the mean gain over G almost unchanged. M gained 0.1188 in $Q$ $[0.057,0.180]$ and R gained 0.1203, giving $-0.0014$ $[-0.071,0.066]$ for M minus R before rounding the inputs. The donor with the highest mean $Q$ on two calibration recordings per block (F) gained 0.1314 over G. We specified R after seeing M and F but before fitting the reassigned models. \apptab{main} gives pitch and identity outcomes.

\subsection{Averaging over all assignments}
The result for R depends on one permutation. To average over every assignment with the observed counts, we used all 144 cells, each with four queries and two seeds (1,152 conversions).

Let $c_{bd}$ be the number of times $M$ selects donor $d$ in block $b$. For a target in this block we define
\begin{equation}
 A_t=\sum_d \frac{c_{bd}}{12}Y_t(d),\qquad
 U_t=\frac{1}{6}\sum_d Y_t(d).
 \label{m:freq}
\end{equation}
$U_t$ gives each of the six donors the same probability. $A_t$ instead averages over permutations of the observed donor labels, including those that leave a recipient's pairing intact. Moving from $U_t$ to $A_t$ changes how often each donor is used, without favoring any particular recipient.

Uniform sampling improved expected $Q$ over G by 0.1101, with gains for 21 of 24 recipients. The top two donors by frequency accounted for eight of twelve choices in one block and ten in the other. Weighting by these frequencies added 0.0087 points. At fixed counts, the pairing gain $Y_t(M(t))-A_t$ averaged $+0.000027$. Its descriptive 95\% interval was $[-0.0341,0.0359]$ in 32,000 target resamples at fixed frequencies and $[-0.0281,0.0270]$ when we recomputed frequencies in each of 32,000 block-stratified draws.

The near-zero mean conceals large differences between recipients (Fig.~\ref{m:six}). Relative to $A_t$, the nearest donor ranked first for T21, 0.191 points above expectation, and last for T03, 0.173 below. Both singers nevertheless gained in BYOL cosine.

\begin{figure*}[!t]
\centering\includegraphics[width=.975\textwidth]{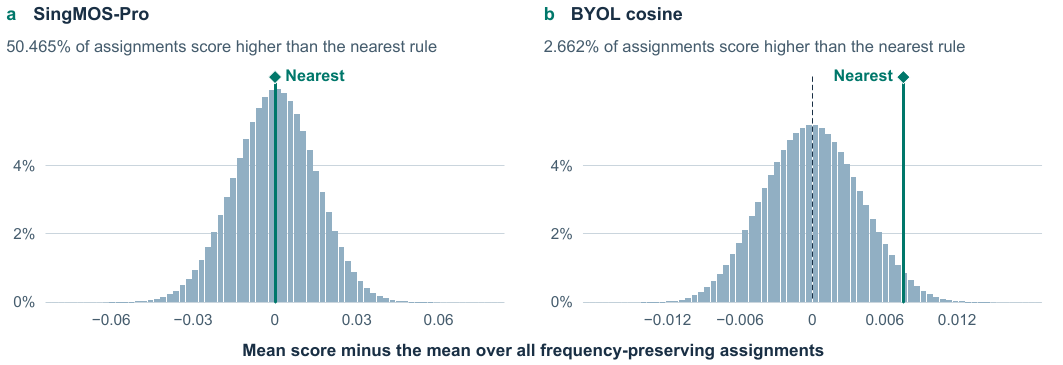}
\caption{Exact distribution over 9,220,780,800 assignments using the observed donor frequencies. Heights give the fraction of assignments in each bin. Zero is the mean over assignments. The green marker shows retrieval by cosine. The nearest assignment lies near the center of the singing score distribution and in the upper tail of the similarity distribution.}
\label{m:exact}
\end{figure*}

Across all 24 recipients, M gained 0.0075 in $S$ over $A$, with increases for 17. The two measures place M in different parts of the assignment distribution (Fig.~\ref{m:exact}). Of the allocations with the same donor frequencies, 50.465\% exceeded M on $Q$, 2.662\% on $S$ and 0.997\% on both.

We computed these descriptive ranks exactly by sorting the totals in one block and counting how many, combined with each total in the other block, exceeded M. The blocks allow 332,640 and 27,720 assignments, respectively (Section~\ref{a-matrix}).

\begin{table}[!t]
\centering
\caption{SingMOS-Pro differences by assignment in the six-donor experiment. Each block has 12 targets. The final three rows sum to the first before rounding.}
\label{m:account}
\small\setlength{\tabcolsep}{4.4pt}
\begin{tabular}{@{}lrrrr@{}}\toprule
Contrast & Female & Male & Pooled & Higher\\\midrule
M $-$ G & $+.0504$ & $+.1873$ & $+.1188$ & 17/24\\
M $-$ R & $-.0233$ & $+.0204$ & $-.0014$ & 14/24\\\midrule
$U-$ G & $+.0708$ & $+.1494$ & $+.1101$ & 21/24\\
$A-U$ & $+.0065$ & $+.0109$ & $+.0087$ & 14/24\\
M $-A$ & $-.0270$ & $+.0271$ & $+.00003$ & 13/24\\\bottomrule
\end{tabular}
\end{table}

Table~\ref{m:account} gives the three contributions to the nearest donor's gain over G. For each recipient,
\begin{align}
Y_t(M(t))-Y_t(G)={}&U_t-Y_t(G) \nonumber\\
 &{}+(A_t-U_t)+(Y_t(M(t))-A_t).
\end{align}
Both blocks benefited on average from using a trained donor and from weighting by frequency. The pairing term changed sign across blocks. Since each block contains different donors as well as different recipients, the contrast confounds donor pool with recipient sex.

\subsection{Dependence on the identity reference}
Because BYOL supplied the search criterion, an independent identity check is particularly useful here. We repeated the comparison with ECAPA on three common performances. Low energy in two references left 22 recipients. We recalculated donor frequencies within each block of eleven and held recipients, inputs and seeds fixed as we varied the reference.

The ECAPA gain fell from $+0.0150$ on the primary references to $+0.0070$ on two other works per singer. The individual works gave $+0.0038$ and $+0.0102$. The paired difference was $+0.0080$ $[-0.0007,0.0167]$.

\begin{table}[!t]
\centering\small
\caption{Matching gain in ECAPA cosine on a common set of 22 recipients and three input recordings. The frequency column identifies whose nearest assignments supply the weights.}
\label{m:references}
\setlength{\tabcolsep}{3.1pt}
\begin{tabular}{@{}lrrr@{}}\toprule
References & Frequency & Gain & 95\% interval\\\midrule
Primary & 24 & $+.0159$ & $[+.0043,+.0274]$\\
Two additional works & 24 & $+.0075$ & $[-.0022,+.0166]$\\
Primary & 22 & $+.0150$ & $[+.0032,+.0267]$\\
Two additional works & 22 & $+.0070$ & $[-.0029,+.0164]$\\\bottomrule
\end{tabular}
\end{table} Table~\ref{m:references} and \appfig{pairedref} show that the estimate shifted more with the reference protocol than with the choice of donor frequencies. The protocols also differ in how they treat quiet windows. We used the extra works only to evaluate short runs because native training included them.

The recording used for retrieval also matters. We fixed the training passage and update count, then repeated the search with one continuous 30-second passage containing an earlier ten-second excerpt. The nearest donor changed for 12 of 24 recipients (\appfig{reroute}), with little indication of a consistent direction after adaptation. In those 12, $Q$ changed by $-0.0246$ $[-0.0964,0.0476]$ and $S$ by $+0.0005$ $[-0.0151,0.0146]$.

\subsection{Search size and repeated recordings}
We first assessed pool size before adaptation. Each of the 96 bank singers could retrieve any of the other 47 in the same block.

\begin{figure*}[!t]
\centering\includegraphics[width=\textwidth]{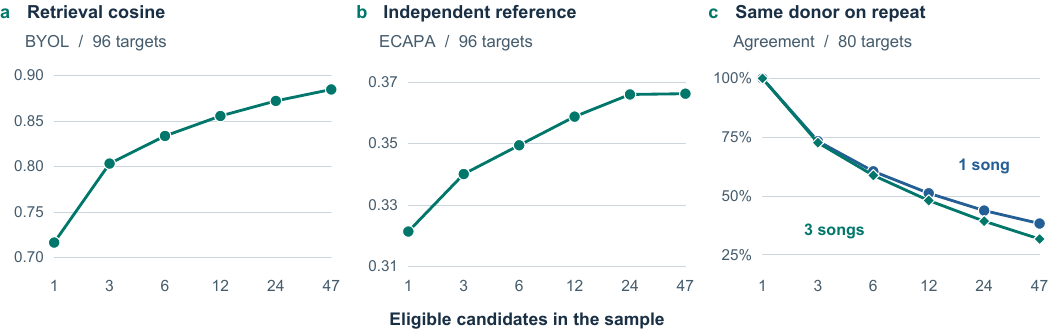}
\caption{Expected performance of the search before adaptation. We average over uniformly drawn subsets of each size. Panels (a) and (b) use the same ranking and different recordings for the independent check. Panel (c) repeats the search with two disjoint 30-second samples from a target. Both samples use one work or each uses three works.}
\label{m:pool}
\end{figure*}

With candidates ranked by decreasing cosine, rank $r$ wins a random subset of size $k$ if its other members all rank lower. Its probability of selection is
\begin{equation}
 \Pr(r\mid k)=\frac{C(47-r,k-1)}{C(47,k)}.
\end{equation}
We averaged the reference scores over subsets using these probabilities, holding ranks fixed when we substituted signal-checked windows for two quiet references. Expanding the pool from six to 47 increased expected retrieval cosine by 0.0511 but ECAPA cosine on separate recordings by only 0.0168. From 24 to 47 candidates the latter changed by just 0.00025 $[-0.0100,0.0104]$ (Fig.~\ref{m:pool}).

We repeated the search on two disjoint halves of each singer's recordings. Among 80 singers with complete energy coverage, two 30-second passages from individual works returned the same winner in 38.3\% of searches over 47 candidates. Two sets of three ten-second excerpts agreed in 31.8\%. Despite this lower agreement, sampling three works increased mean ECAPA cosine by 0.0112 $[0.0041,0.0184]$.

\subsection{Adaptation with 47 eligible donors}
We adapted models for 24 other bank singers, twelve per block, excluding T, the original donor roster and the 16-singer duration study. Each could use any of the other 47 E200 models in the block. We used one seed, five songs and 20 epochs across starts. Reassignment preserved counts and excluded self matches (\appsec{sec:big}). The change of recipients precludes a direct estimate of the effect of pool size.

Using a single E200 development winner per block raised $Q$ by 0.0839 over the nearest start $[0.0239,0.1464]$, with gains for 15 recipients. Omitting each song in turn left the advantage between 0.0515 and 0.1114. Against reassignment, the nearest rule changed the mean singing score by $-0.0198$ $[-0.0807,0.0456]$ and similarity by $+0.0030$ $[-0.0159,0.0207]$.

\section{Transfer of generator and discriminator weights}
\subsection{Generator and discriminator}
Only the generator runs at inference, yet both networks update during adaptation. A singer discriminator could therefore affect the final conversion by changing the gradients that the generator receives during those few updates. We crossed singer and generic initializations of the two networks, holding the loss and update schedule fixed. For instance, we could train the singer generator against a fresh copy of the generic discriminator, or reverse their origins. Write $Y_{gd}$ for the endpoint, where $g,d$ denote singer (1) or generic (0) weights for generator and discriminator, respectively. The generator's marginal effect is
\begin{equation}
 \tfrac12\{(Y_{10}-Y_{00})+(Y_{11}-Y_{01})\}.
\end{equation}
We also compute the discriminator effect by exchanging the roles of the indices.

In a discovery subset of six singers, one per combination of block and update count, keeping the generic discriminator appeared to help. $Y_{10}$ exceeded $Y_{11}$ by 0.060 on $Q$. We then specified two contrasts and fitted the mixed starts for the remaining 18 singers. Here the gain fell to 0.0068 $[-0.0397,0.0537]$, with opposite signs across seeds. T15 gained 0.203 and T21 lost 0.207. With the discriminator fixed at its generic initialization, transferring the singer generator raised $Q$ by 0.1389 $[0.0757,0.2010]$. Both intervals use the 97.5\% level.

Across 24 targets the generator's marginal effect was $+0.1391$ and the discriminator's was $-0.0203$. The interaction averaged 0.0002, although its sign varied by recipient (Section~\ref{app:targets}, \apptab{gd}). We therefore focused the next comparison on the generator, keeping the discriminator at the same generic initialization for all recipients.

\subsection{Speaker embedding and the rest of the generator}
The speaker embedding is an obvious candidate for carrying information about the donor. We crossed its origin with that of the rest of the generator (the \emph{body}), starting each discriminator at generic weights. We initialized the embedding with either the singer's learned row or row zero of the generic table and trained both generator components. The two mixed conditions and two seeds added 96 trajectories.

For body source $i$ and speaker-vector source $j$, write the endpoint as $Z_{ij}$. The difference between their marginal effects simplifies to $Z_{10}-Z_{01}$. Comparing these two mixed starts directly pairs the transfers within each recipient (Table~\ref{m:body}).

\begin{table}[!t]
\centering\small
\caption{Generator interventions on 24 singers. Each marginal effect averages over the other component. The last row directly compares the two mixed starts.}
\label{m:body}
\setlength{\tabcolsep}{4pt}
\begin{tabular}{@{}lrrr@{}}\toprule
Singer weights transferred & $\Delta Q$ & $\Delta P$ & $\Delta S$\\\midrule
Body, marginal & $+.1211$ & $-.2826$ & $+.0074$\\
Vector, marginal & $+.0180$ & $+.0103$ & $-.0002$\\
Whole generator vs.\ generic & $+.1390$ & $-.2723$ & $+.0072$\\
Body only vs.\ vector only & $+.1031$ & $-.2929$ & $+.0076$\\\bottomrule
\end{tabular}
\end{table}

\begin{figure}[!t]
\centering\includegraphics[width=\linewidth]{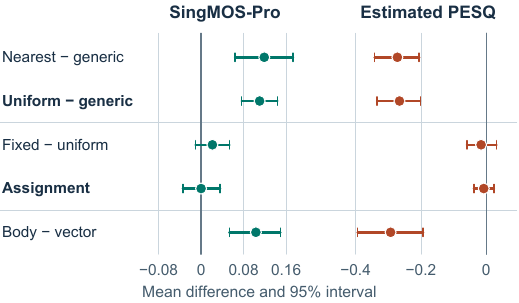}
\caption{Quality differences in the complete matrix. Uniform averages all six donors. Assignment compares the nearest donor with the frequency-preserving expectation. The last row uses a generic discriminator throughout. Bars show descriptive 95\% intervals from 32,000 recipient resamples with fixed assignment frequencies.}
\label{m:shifts}
\end{figure}

The advantage of the singer generator survived replacing its speaker vector. The body alone gained 0.1031 points in mean $Q$ over the vector alone, with the body winning for 17 of the 24 recipients. Only three favored the body on $P$. Intervals for the mean changes were $[0.0532,0.1491]$ and $[-0.3939,-0.1934]$, respectively. The whole singer checkpoint produced the same split between predictors (Fig.~\ref{m:shifts}). The body includes the posterior encoder, flow and waveform decoder, so the estimate covers their joint influence on subsequent optimization.

\subsection{Residual alignment with the donor}
Starting from a singer model could also leave traces of that singer in the output. Testing this directly is difficult because the retrieval step already favors donors whose embeddings resemble the target. We therefore compared 192 pairs of outputs from M and R, with the same target voice and performance in each pair.

Let $z_M,z_R$ be the two unit output embeddings and $d_M,d_R$ the corresponding donor centroids. A symmetric alignment score is
\begin{equation}
 L=\tfrac12(z_M-z_R)^\top(d_M-d_R).
\end{equation}
A positive value means that, on average, each output lies closer to its own donor than to the other donor. We repeated the calculation after projecting the donor difference off the span of the target support, the reference and the source performance. Keeping the residual length makes the two scores directly comparable as projections.

Projecting out the three directions reduced mean alignment from 0.00967 to 0.00759. The residual remained positive for 20 of 24 singers and on average for each of the four inputs, with seed means of 0.00762 and 0.00757. Conversely, projecting the target reference off the two donor directions left positive alignment with the target ($+0.00970$). The encoder thus retains traces of both voices, although recording conditions and vocal style can also affect these projections (\appfig{mechanism}).

\section{Donor choice during the first updates}
\subsection{Exchanging donors at fixed frequencies}
The endpoint comparisons leave open a practical reason to match voices. If adaptation stops after only a few updates, how much of the initial resemblance persists? We converted the same queries before training and at successive checkpoints. Let $D_u$ denote the nearest donor's advantage over reassignment in ECAPA cosine after $u$ successful update pairs. Its change from baseline is $D_u-D_0$.

\begin{figure*}[!t]
\centering\includegraphics[width=\textwidth]{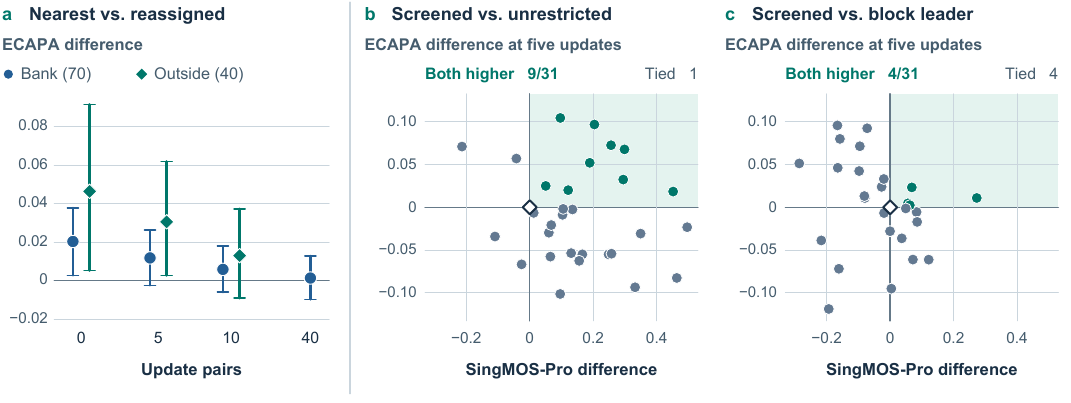}
\caption{Early adaptation. (a) Nearest minus reassigned ECAPA cosine. Bars give 95\% intervals from resampling exchanges and source performers. (b, c) The same 31 singers after five updates. Each point compares matching within the six highest-scoring donors with matching among all 47 or using the highest-scoring donor directly. Green points indicate gains on both measures. The open diamond pools identical choices at zero.}
\label{m:early}
\end{figure*}

Within the bank, 70 recipients each had 47 candidates in their block and five queries. We exchanged donors in pairs or cycles of three to preserve their counts. For 41 singers outside the bank, the search covered all 96 donors. The closest voice determined the block from which we drew the comparison models. This allowed us to include singers for whom the service had no prior group label. We converted two English and two Korean performances, retaining all 41 singers for quality. One reference failed the energy screen, leaving 40 for ECAPA.

We held each recipient's three ten-second excerpts and training seed fixed across assignments. The two panels share one performance. We analyze them separately, weighting the two blocks equally within the bank and the individual singers equally outside it.

For the 40 outside recipients, much of the initial ECAPA advantage had dissipated by the tenth update. The mean gap fell from 0.0463 before training to 0.0305 after five updates and 0.0129 after ten (Fig.~\ref{m:early}a). In 20,000 draws over exchanges and source performers, $D_{10}-D_0$ was $-0.0334$ $[-0.0609,-0.0076]$, or $-0.0333$ after removing the incomplete exchange. The intervals spanned zero for both the earlier change, $D_5-D_0=-0.0158$ $[-0.0350,0.0028]$, and the remaining gap at ten updates $[-0.0093,0.0372]$.

Within the bank the ECAPA gap fell from 0.0202 to 0.0012 by update 40. The ten-update advantage of 0.0301 on $Q$ was sensitive to the treatment of songs. Its interval was $[0.0018,0.0577]$ with songs fixed and $[-0.0017,0.0640]$ with source performers resampled.
\begin{figure*}[!t]
\centering\includegraphics[width=\textwidth]{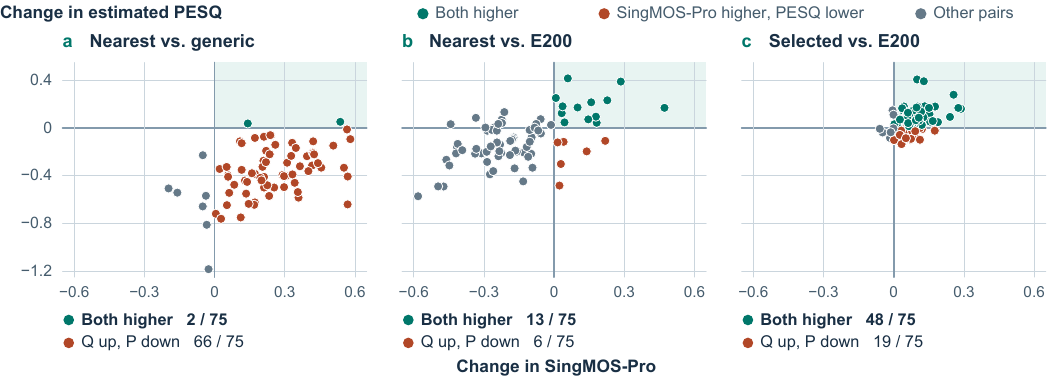}
\caption{A comparison on the same 75 singers and 21 performances. Each point averages the differences for one singer. In (a) we change the start of short adaptation. In (b) we compare the nearest start with full training. In (c) we change only the checkpoint used for native conversion. The axes are common across panels. One singer in (c) retained E200.}
\label{m:three}
\end{figure*}

\subsection{Selecting the highest-scoring donor}
Exchanging the closest models tests the value of pairing, but a service can also choose donors by how well they convert other songs. We ranked eligible E200 models by mean $Q$ on the bank development recordings and called the highest in each block the leader. For an outside singer we kept the block chosen by retrieval and compared the nearest donor against that leader. We used the same singing predictor to rank and evaluate models, on different recordings.

\begin{table}[!t]
\centering\small
\caption{Block leader minus nearest donor. Positive differences favor the leader. Intervals resample recipients and source performers. Outside the bank, $n=41$ for $Q$ and 40 for ECAPA.}
\label{m:leaders}
\setlength{\tabcolsep}{3.4pt}
\begin{tabular}{@{}llrr@{}}\toprule
Targets & Updates & $\Delta Q$ [95\%] & $\Delta$ECAPA\\\midrule
Bank (70) & 5 & $+.155\ [+.050,+.247]$ & $-.0075$\\
 & 10 & $+.075\ [-.019,+.156]$ & $-.0007$\\
Outside & 5 & $+.216\ [+.131,+.305]$ & $-.0145$\\
 & 10 & $+.155\ [+.067,+.242]$ & $-.0025$\\\bottomrule
\end{tabular}
\end{table}

The leaders' advantage on $Q$ fell from 0.287 points inside the bank and 0.397 outside before adaptation to 0.155 and 0.216 after five updates (Table~\ref{m:leaders}). At that point the nearest donor still held a small mean advantage on ECAPA. By update ten the gaps on both measures had narrowed, with ECAPA intervals of $[-.017,.016]$ and $[-.029,.022]$, respectively.

Would matching help if we first excluded low-scoring donors? For 31 of the 70 bank singers, we restricted retrieval to the six highest-scoring models. At five updates this gained 0.156 in $Q$ over searching all 47 candidates. Against using the leader directly, however, the screened match changed $Q$ by $-0.0285$ at five updates and $+0.0080$ at ten, with ECAPA changes of $+0.0018$ and $+0.0010$. All four intervals spanned zero (\apptab{screen-leader}).

Of the 31 singers, 26 gained on $Q$ over unrestricted matching and nine of those also gained on ECAPA (Fig.~\ref{m:early}b,c). Against the leader, 11 gained on $Q$ and four on both measures. The search returned the leader itself for four others. Screening changed both the size and quality of the pool, whereas we had chosen the six donors in T before ranking them on development recordings.

\section{When the quality predictors disagree}
\label{m:reverse}
\subsection{Full training as a common comparator}
The two predictors disagreed most sharply about the generic start. For 67 of 75 singers, the speech model assigned a higher predicted PESQ to 30-second generic adaptation than to native E200. SingMOS-Pro favored the short run for just four. Yet when we changed only the checkpoint used for native conversion, both predictors favored the development choice over E200 on average.

These 75 singers belong to N and fall outside T. We excluded four validation performances by singers on the target or donor roster and five used for a previous identity check. All 6,300 short-run outputs on the remaining 21 recordings by 13 performers had both scores. We compared H and G with each singer's E200 and development-selected checkpoints.

\begin{table}[!t]
\centering\small
\caption{Mean differences and counts of singers with a higher score among the 75 in Fig.~\ref{m:three}.}
\label{m:anchor}
\setlength{\tabcolsep}{3.0pt}
\begin{tabular}{@{}lrrrrr@{}}\toprule
Comparison & $\Delta Q$ & $\Delta P$ & $Q$ up & $P$ up & Both\\\midrule
Nearest vs.\ generic & $+.2316$ & $-.3762$ & 68 & 2 & 2\\
Nearest vs.\ E200 & $-.1469$ & $-.0976$ & 19 & 25 & 13\\
Generic vs.\ E200 & $-.3784$ & $+.2786$ & 4 & 67 & 4\\
Selected vs.\ E200 & $+.0856$ & $+.0593$ & 67 & 50 & 48\\
Nearest vs.\ selected & $-.2324$ & $-.1569$ & 10 & 18 & 6\\\bottomrule
\end{tabular}
\end{table}

For 66 of 75 singers, H exceeded G on $Q$ and fell below it on $P$ (Fig.~\ref{m:three}a). Both predictors ranked E200 above H on average, while G scored 0.378 below E200 on $Q$ and 0.279 above it on $P$ (Table~\ref{m:anchor}). The two orderings thus disagreed over where to place G. Both orderings held for 19 of 21 recording means but only 392 of 1,575 singer--recording pairs (\appfig{orders}).

The same disagreement arose when the donor was fixed. We obtained both scores for 3,760 outputs in T. Relative to G, the fixed donor raised mean $Q$ from 3.160 to 3.291 and lowered $P$ from 1.941 to 1.660, with 18 of 24 targets moving in both of these directions.

\subsection{Equalizing the input to both predictors}
One potential explanation is that the speech predictor drops quiet windows. On the four 40-second queries in T, requiring all ten speech windows to be usable kept 74 of 96 target--recording pairs for F versus G. The differences remained opposite in sign ($+0.1687$ on $Q$ and $-0.2945$ on $P$).

We next gave both predictors identical 16-kHz samples from seconds 15--25 of 648 distinct conversions. M, F and G used two seeds each and shared outputs when M and F chose the same donor. Each E200 conversion entered once. M minus G averaged $+0.1066$ in $Q$ $[0.0455,0.1702]$ and $-0.3110$ in $P$ $[-0.4012,-0.2271]$. Changing the resampler shifted the gaps by less than 0.003, and matching levels left them unchanged to four decimals. SQUIM normalizes amplitude internally \cite{squimforward}.

Window length mattered more for the singing predictor. Dividing the same excerpt into four, four and two seconds and weighting by duration reduced its advantage for M by 0.0814 $[0.0408,0.1231]$ to $+0.0251$ $[-0.0274,0.0762]$, while the speech gap remained $-0.2994$. With three adjacent ten-second windows the gaps were $+0.1414$ in $Q$ and $-0.2658$ in $P$. Intervals use 10,000 target resamples.

\subsection{Spectral differences on the scoring input}
Two differences in the generic outputs fell within the range of signals available to both predictors. For all 24 singers, G showed less frame-to-frame spectral change than native E200. Mean spectral flux, the distance between successive normalized magnitude spectra, was 0.331 for G, 0.371 for M and 0.396 for E200. Relative to M, G also had a smaller share of its energy at high frequencies, by 2.04 dB at 4--6 kHz and 2.44 dB at 6--8 kHz. The latter difference held for all 24 singers (\apptab{inband}).

We compared paired outputs of the same performance. For each of 18 frequency bands we moved the relative levels on the two sides halfway toward each other, limiting the correction to 6 dB per side. Reversing the correction moved the two spectra apart. A separate operation changed local amplitude measured in 80-ms windows with a 20-ms hop and a 9-dB limit. Each operation preserved duration and restored the original file level. Section~\ref{app:readouts} describes the filters, pitch checks and Whisper transcripts \cite{radford2023whisper}.

\begin{figure}[!t]
\centering\includegraphics[width=\linewidth]{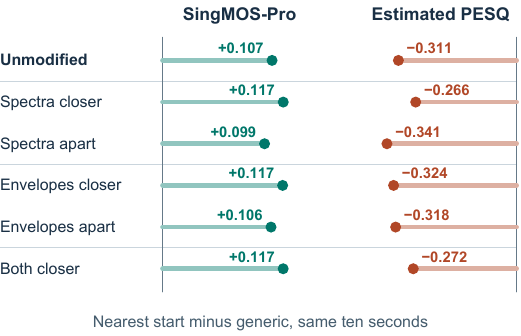}
\caption{Nearest minus generic on the same central ten seconds. Each edit changes both outputs. Negative values on the right favor generic adaptation. The text gives the magnitude of that advantage.}
\label{m:wave}
\end{figure}

Bringing the long-term spectra closer reduced the root mean square band difference from 2.77 to 0.70 dB. The advantage of G over M on $P$ narrowed from 0.311 to 0.266, a change of $-0.0455$ $[-0.0582,-0.0332]$. Moving the spectra apart widened it to 0.341, a change of $+0.0301$ $[0.0171,0.0436]$. Most of the gap persisted under either edit (Fig.~\ref{m:wave}). On the Japanese performance even the direction differed, with spectral matching widening the gap. Section~\ref{a-filter-grid} gives results by recording and for a fixed low-pass filter.

\section{Further comparisons and discussion}
\subsection{Choosing a donor with limited material}
A uniform draw from six eligible donors yielded 0.110 of the nearest rule's 0.119-point gain over generic initialization on SingMOS-Pro. Nearly all of the rest came from how often the rule chose each donor. The specific pairings contributed little on average.

For a new singer, we would let the closest voice identify a block and try its development winner first. At five updates the winner still led by 0.216 points, down from 0.397 before adaptation. Both policies used the same routing step, leaving its value open.

T21 and T03 illustrate the remaining challenge. To improve on a fixed choice, a matching rule must predict which recipients benefit from a particular donor beyond what its average performance would suggest. Even the way we sample the voice matters. A single passage in place of three excerpts changed the nearest donor for 12 of 24 recipients.

The network swaps locate most of the gain on the singing predictor in the generator body. A singer checkpoint combines specialization to one voice with additional training. A multi-singer model with a matched training history would help distinguish these contributions.

In the 30- and 180-second comparison, the generic model closed part of the gap during the extra updates on longer excerpts. For a service trying to reduce fitting time, we would also examine how often it needs to write checkpoints. Saving weights occupied more than two thirds of the measured time in our short runs.

\subsection{Identity and choice of reference}
The nearest assignment ranked high on BYOL cosine, a measure that also drove retrieval. With the independent ECAPA encoder, changing the reference from one work to two others reduced the estimated mean advantage. The interval for that difference included zero (Table~\ref{m:references}).

To see how the choice of encoder affects an individual decision, we compared 94 singers with usable ECAPA references on the same 21 queries as in Fig.~\ref{m:three}. We averaged the two short-run seeds within each recording before computing singer means.

\begin{table}[!t]
\centering\small
\caption{Joint gains among 94 singers. All columns use the same singers and 21 queries. $I$ denotes ECAPA cosine. Counts require a strict increase on every listed measure.}
\label{m:joint94}
\setlength{\tabcolsep}{4pt}
\begin{tabular}{@{}llrrr@{}}\toprule
Support & Alternative to H & $\Delta I$ & $Q,I$ up & $Q,S,I$ up\\\midrule
30 s & Generic, 30 s & $+.0303$ & 59 & 29\\
 & Native E200 & $-.0517$ & 5 & 3\\
180 s & Generic, 180 s & $+.0139$ & 56 & 32\\
 & Native E200 & $-.0210$ & 9 & 7\\\bottomrule
\end{tabular}
\end{table}

At 30 seconds, 59 singers gained on both $Q$ and ECAPA over generic adaptation. Requiring a gain in BYOL cosine as well reduced that count to 29. Against E200 the corresponding counts were five and three (Table~\ref{m:joint94}). The two encoders disagreed on the direction of change for 41 of 94 singers against G and 42 against E200. We weight singers equally here. The earlier block-weighted comparison in \apptab{wide} includes two more singers for $Q$ and $S$.

\subsection{A zero-shot comparison}
We gave SoulX \cite{soulx} the same 30 seconds at inference without fitting a model to the target. On T its mean $Q$ was 3.658, compared with 3.279 for M and 3.398 for native E200. For the 22 targets and three common queries with strict coverage, ECAPA cosine averaged 0.537, 0.526 and 0.559, respectively. After warmup a 40-second query took a median of 1.23 seconds for M (48-kHz FP32) and 24.32 seconds for SoulX (24-kHz FP16). These times exclude startup and the one-time RVC fit. We scored both systems from 44.1-kHz exports (\apptab{runtime-review}).

\subsection{Retrieving a feature at inference}
At inference, the feature index retrieves individual frames from the target support. We held the 24 fitted models fixed and repeated conversion with a target index at mixing rate 0.5 for one training seed. The mean changes were $+0.0304$ in $Q$ $[-0.0025,0.0635]$ and $+0.0011$ in $S$ $[-0.0030,0.0054]$. Seven singers gained on both and five lost on both. Active-window ECAPA cosine rose by 0.0111. 

\subsection{Interpreting the reversal}
We give SingMOS-Pro priority because it was trained on judgments of singing. SQUIM lets us check how much our conclusions depend on that choice. Both predictors favored selecting native checkpoints on separate recordings over retaining E200 ($+0.086$ in $Q$, $+0.059$ in $P$). Their disagreement about the short runs persisted when we gave them identical samples. The singing predictor itself was sensitive to how much context each sample retained.

A speech model trained on noisy and enhanced audiobook recordings may favor the weaker upper bands and lower spectral flux of the generic outputs. The two spectral edits moved the predicted PESQ gap in opposite directions. Yet reducing the spectral distance from 2.77 to 0.70 dB left a 0.266-point gap in favor of generic adaptation. One filter per excerpt can alter short-time spectra without matching frame-level dynamics, so the residual cannot be attributed to modulation alone. Pitch-synchronous analysis could distinguish changes in harmonic energy from changes in high-frequency noise. A listening test could then use paired excerpts from the same performance to establish which of these changes listeners hear and which version they prefer.

\subsection{Data availability and overlap}
Our companion study, \emph{Checkpoint Selection and Adaptation Dynamics in Singing Voice Conversion Banks}, asks which model to keep for each singer. We vary the donor and the weights transferred. Our 137 targets occur among its 138 singers. Both studies use the same E200, E500 and development-selected native baselines on 2,876 eligible singer--recording pairs. The comparison in Section~VIII covers 1,575 of these pairs (75 singers, 21 recordings). The companion transfer study uses our 30-second nearest-donor runs as its E200 donor baseline on 2,853 pairs with two seeds each. Its duration study supplies 288 of our 936 filter-test conversions.

The ancillary files contain coded scores and analysis scripts. We withhold recordings, converted vocals and model weights pending verification of public redistribution rights for the music and performances.

\section{Conclusion}
With 30 seconds of target singing, a nearby donor improved SingMOS-Pro over generic adaptation for 87 of 96 singers, but only 22 surpassed full training at E200. The controlled experiment helps explain the first result. The mean singing score under nearest pairing differed by less than 0.001 points from the average over assignments with the same donor counts. Pairing improved mean target cosine on the retrieval encoder. With an independent encoder, the estimate varied with the choice of reference recording.

For a service limited to a few updates, we would choose the starting model within a group by its conversion scores on separate recordings and assess target resemblance independently after adaptation.

\section*{Acknowledgments and tool use}
We are especially grateful to Qinan~Li for the inspiration and ideas shared in our many conversations about creating music. We thank Xiuzhen~Duan, Haijuan~Yuan, Yujie~Tian, and Yueting~Xiong for their support and feedback.

The lead researcher conceived the study, initiated each experiment, led its design and verified the reported results. We used ChatGPT and Codex (OpenAI) to write code for training, evaluation, statistical analysis and plotting, automate cloud job submission and monitoring, and cross-check numerical results. The tools also assisted with literature searches, protocol refinement and the drafting and revision of the abstract, main text, figure captions and supplement.

\begingroup
\interlinepenalty=10000
\raggedright
\setlength{\emergencystretch}{2em}
\IEEEtriggeratref{24}


\endgroup
\clearpage
\makeatletter
\setlength{\textwidth}{502pt}
\setlength{\textheight}{686pt}
\setlength{\topmargin}{-42pt}
\setlength{\headheight}{13pt}
\setlength{\headsep}{13pt}
\setlength{\footskip}{24pt}
\setlength{\oddsidemargin}{-16pt}
\setlength{\evensidemargin}{-16pt}
\onecolumn
\def\ps@suppl{%
\def\@oddhead{\color{teal}\small\textsc{Singer initialization and voice matching}\hfil\color{ink}\hyperlink{page.1}{Article}\enspace / \enspace\hyperref[sup:start]{Appendix index}\enspace / \enspace\thepage}%
\let\@evenhead\@oddhead
\def\@oddfoot{}\let\@evenfoot\@oddfoot}
\pagestyle{suppl}
\setlength{\parindent}{0pt}
\setlength{\parskip}{3.7pt}
\def\normalsize{\@setfontsize\normalsize{10.6pt}{13pt}\abovedisplayskip=6pt\belowdisplayskip=6pt\abovedisplayshortskip=1pt\belowdisplayshortskip=4pt}
\def\small{\@setfontsize\small{9.6pt}{11.4pt}}
\def\footnotesize{\@setfontsize\footnotesize{9pt}{10.5pt}}
\normalsize
\raggedbottom
\setcounter{figure}{0}\setcounter{table}{0}\setcounter{section}{0}
\setcounter{subsection}{0}\setcounter{subsubsection}{0}
\def\thefigure{S\arabic{figure}}
\def\thetable{S\arabic{table}}
\def\theHfigure{sup.\arabic{figure}}
\def\theHtable{sup.\arabic{table}}
\def\thesection{S\arabic{section}}
\def\thesubsection{\thesection.\arabic{subsection}}
\def\thesubsubsection{\thesubsection.\arabic{subsubsection}}
\def\theHsection{sup.\arabic{section}}
\def\theHsubsection{\theHsection.\arabic{subsection}}
\def\theHsubsubsection{\theHsubsection.\arabic{subsubsection}}
\def\section{\@startsection{section}{1}{0pt}{-7pt}{5pt}{\color{ink}\fontsize{15pt}{17.6pt}\selectfont\bfseries\raggedright}}
\def\subsection{\@startsection{subsection}{2}{0pt}{-7pt}{3pt}{\color{ink}\fontsize{12.5pt}{14.5pt}\selectfont\bfseries\raggedright}}
\def\subsubsection{\@startsection{subsubsection}{3}{0pt}{-6pt}{3pt}{\color{teal}\fontsize{11pt}{13pt}\selectfont\bfseries\raggedright}}
\def\@seccntformat#1{\textcolor{teal}{\csname the#1\endcsname}\quad}
\renewcommand{\paragraph}[1]{\par\smallskip\noindent\textbf{#1}\enspace\ignorespaces}
\renewcommand{\figurename}{Fig.}
\renewcommand{\tablename}{Table}
\def\fnum@figure{\figurename~\thefigure}
\def\fnum@table{\tablename~\thetable}
\long\def\@makecaption#1#2{\par\vspace{2pt}\noindent\parbox{\linewidth}{\small\raggedright\textcolor{teal}{\textbf{#1.}}\enspace #2\strut}\par\vspace{3pt}}
\newenvironment{suppfig}{\par\smallskip\noindent\begin{minipage}{\linewidth}\def\@captype{figure}\normalfont\normalsize\centering\setlength{\parskip}{0pt}}{\end{minipage}\par\smallskip}
\newenvironment{supptab}{\par\smallskip\noindent\begin{minipage}{\linewidth}\def\@captype{table}\normalfont\small\centering\setlength{\parskip}{0pt}}{\end{minipage}\par\smallskip}
\makeatother
\newcommand{\shead}[1]{\par\noindent\textcolor{teal}{\small\bfseries #1}\par}
\newcommand{\supref}[4]{\par\noindent\makebox[27pt][l]{\textcolor{teal}{\bfseries\ref{#1}}}\makebox[243pt][l]{\hyperref[#1]{#2}}\makebox[100pt][l]{\fontsize{8.4pt}{9.8pt}\selectfont #3}\makebox[108pt][l]{\fontsize{8.4pt}{9.8pt}\selectfont #4}\makebox[23pt][r]{\pageref{#1}}\par}
\newcommand{\supfields}{\par\smallskip\noindent\makebox[270pt][l]{\textbf{Section}}\makebox[100pt][l]{\textbf{Figures}}\makebox[108pt][l]{\textbf{Tables}}\makebox[23pt][r]{\textbf{Page}}\par}
\newcommand{\sdivider}[1]{\vskip4pt\noindent{\color{ink}\bfseries #1}\par\vspace{1pt}\hrule height .25pt\vspace{1pt}}
\phantomsection\label{sup:start}
\pdfbookmark[1]{Supplementary material}{supplement-contents}
{\color{teal}\small\bfseries SUPPLEMENTARY MATERIAL\par}
{\fontsize{18pt}{21pt}\selectfont\color{ink}\bfseries Separating Singer Initialization from Voice Matching in Few-Shot Singing Voice Conversion\par}
$Q$ denotes SingMOS-Pro, $P$ the speech model's estimate of PESQ and $S$ the BYOL target cosine. T is the 24-singer matrix. N contains 96 bank singers. X contains 41 other singers. T overlaps N and X.
\par\noindent\begin{minipage}{\linewidth}\small\setlength{\parskip}{2.85pt}\supfields
\sdivider{Controls and assignment}
\supref{app:protocol-a}{Recordings, scoring models and reuse}{}{Table~\ref{tab:weightsA}}
\supref{a-all96}{Coded scores and replication files}{}{Table~\ref{tab:net24}}
\supref{a-frozen}{Selection of the twelve donor models}{}{Table~\ref{tab:donor-origin}}
\supref{a-protocol}{Assignment rules and input controls}{}{Table~\ref{tab:studies}\hspace{2.7pt}\ref{tab:main}}
\supref{a-matrix}{All six candidate starts for each recipient}{Fig.~\ref{fig:complete}}{}
\supref{a-weights}{Pairing and network effects}{}{Table~\ref{tab:full}\hspace{2.7pt}\ref{tab:gd}\hspace{2.7pt}\ref{tab:hybrid}}
\supref{a-swaps}{Body and speaker-vector transfers}{Fig.~\ref{fig:offdiag}}{Table~\ref{tab:body}\hspace{2.7pt}\ref{tab:offdiag}}
\supref{a-residual}{Residual alignment with the donor}{Fig.~\ref{fig:mechanism}}{}
\supref{a-cont}{Continuous support and feature retrieval}{Fig.~\ref{fig:reroute}}{Table~\ref{tab:mask}\hspace{2.7pt}\ref{tab:feature-mix}}
\supref{app:reference-more}{Sensitivity to the identity reference}{Fig.~\ref{fig:pairedref}}{Table~\ref{tab:margin}}
\sdivider{Transfer, timing and the candidate pool}
\supref{a-24}{Full training and matched update budgets}{}{Table~\ref{tab:native}\hspace{2.7pt}\ref{tab:bridge}}
\supref{a-bank}{Support duration in the 96-singer bank}{}{Table~\ref{tab:matched96}\hspace{2.7pt}\ref{tab:balance}}
\supref{a-wide}{Identity and pitch on common inputs}{}{Table~\ref{tab:wide}\hspace{2.7pt}\ref{tab:a-repeat}\hspace{2.7pt}\ref{tab:a-common}}
\supref{app:sensitivity}{Recording history, support and training time}{}{Table~\ref{tab:resource}}
\supref{a-benchmarks}{Target coverage and native comparisons}{}{Table~\ref{tab:a-other}\hspace{2.7pt}\ref{tab:Naux}}
\supref{sec:bank-count}{Candidate count and query composition}{Fig.~\ref{fig:bank-sizes}}{}
\supref{sec:big}{Assignment among 47 eligible donors}{}{Table~\ref{tab:large-pool}\hspace{2.7pt}\ref{tab:retrieval-absolute}}
\supref{a-budget}{Fixed donors and the first updates}{}{Table~\ref{tab:context-extra}\hspace{2.7pt}\ref{tab:early}}
\supref{a-swap}{Within-bank and outside assignments}{}{Table~\ref{tab:exchange}}
\supref{a-dyn}{Early changes and exchange sensitivity}{Fig.~\ref{fig:pairing-time}}{}
\supref{a-screen}{Matching after screening on quality}{Fig.~\ref{fig:screen-leader}}{Table~\ref{tab:screen-leader}}
\supref{app:t24}{Reference-conditioned conversion and runtime}{}{Table~\ref{tab:service-check}\hspace{2.7pt}\ref{tab:runtime-review}}
\sdivider{Predictor sensitivity}
\supref{a-contrast}{Paired rankings under changes of comparator}{Fig.~\ref{fig:rank}}{Table~\ref{tab:joint}}
\supref{a-nativeanchor}{Rankings across targets and recordings}{Fig.~\ref{fig:rankunit}}{Table~\ref{tab:extension75}\hspace{2.7pt}\ref{tab:decay}}
\supref{a-filter-grid}{Recording-level reversals and filter effects}{Fig.~\ref{fig:orders}}{Table~\ref{tab:filter}}
\supref{a-signal}{Waveform duration and context}{Fig.~\ref{fig:pairededits}}{Table~\ref{tab:context}}
\supref{a-inband}{Acoustic measurements within the passband}{Fig.~\ref{fig:inband}}{Table~\ref{tab:inband}}
\supref{app:signal}{Paired perturbations across both studies}{Fig.~\ref{fig:corruptions}}{}
\supref{app:readouts}{Signal edits and content checks}{}{}
\supref{app:acpred}{Held-out prediction and paired interventions}{}{Table~\ref{tab:acpred}\hspace{2.7pt}\ref{tab:wavecompareA}\hspace{2.7pt}\ref{tab:specbyinput}}
\end{minipage}

\clearpage
\section{Recordings, scoring models and reuse}\label{app:protocol-a}
\paragraph{Source material.}
We assembled the cohorts from available checkpoints and suitable excerpts in a restricted archive of songs supplied for research. Each excerpt links back to the original performance through its separated vocal stem, which can retain backing voices, leakage or room sound.

\paragraph{Controlled support and references.}
The T manifest contains three support works for each of 24 targets. The paired crops span seconds 45--55 and 30--90 of each retained stem. Thus the ten-second crop lies inside the longer one. We checked the stored sample boundaries and required the short excerpts to pass signal-presence checks. The periodicity test uses normalized autocorrelation on 50-ms frames with a 25-ms hop, candidate frequencies of 65--1,500 Hz, minimum RMS 0.001 and minimum periodicity 0.3. Each crop must contain at least one second passing the periodicity test. A separate energy test for the retrieval profile uses four-second windows with RMS at least 0.001 and at least two usable windows per crop. The screens detect voiced signal. Backing vocals and register coverage require separate checks.

None of the 72 support entries shared a work identifier with the four test inputs. Each target's primary reference came from a separate work. We used the additional references R3 and R4 only for short-run comparisons. Alternate releases of a composition can have different catalog identifiers.

\paragraph{Versions and units.}
The implementation is based on RVC v2 at the upstream revision in \cite{rvc}. The table records weight fingerprints for disambiguation. The time-window diagnostic used PyTorch and TorchAudio 2.4.1 on CPU. All numerical additions use paired differences on existing outputs, including the reassignment and reference checks. The 32,000-draw diagnostics use percentile intervals without multiple-comparison adjustment.

\begin{supptab}\centering\small
\caption{Measurement weights identified by the first 20 hexadecimal digits of the SHA-256 file digest. The input-window tests use the same quality models as the archived comparisons.}
\label{tab:weightsA}
\setlength{\tabcolsep}{12pt}
\begin{tabular}{@{}ll@{}}\toprule
Model & Weight fingerprint\\\midrule
Singer BYOL & \texttt{e658943ca6ec063cbdaf} \\
SingMOS-Pro & \texttt{85be234135b95d026426} \\
SSL backbone & \texttt{ba1dd46c4bfc9588b667} \\
ECAPA-TDNN & \texttt{0575cb64845e6b9a10db} \\
SQUIM Objective & \texttt{2c54586fea83fb5eb539} \\
\bottomrule\end{tabular}
\end{supptab}

\paragraph{Data access and responsibility.}
The source package supplies coded scores and aggregate results. Reproducing the conversions requires access to the restricted recordings and voice models. We also withhold embeddings, transcripts and identity keys. Public use of a voice and redistribution of identifying material require separate permissions.

\clearpage
\section{Coded scores and replication files}\label{a-all96}\label{app:targets}\label{app:Tpaired}\label{app:addmatching}
The accompanying \texttt{anc/} directory contains coded measurements. Singer codes overlap across cohorts. Twenty-one targets in T belong to N and three belong to X.

\subsection{Starting models and pairings}
\texttt{A\_donor\_matrix\_24x7.csv} contains six donor starts plus the generic start for each of 24 recipients. The 144 donor cells include 66 observed under the initial rules and 78 evaluated subsequently. Each cell averages the same four input performances and two training seeds. M, R and F are assignment indicators. Several indicators can select the same cell. \texttt{A\_controlled\_queries.csv} retains the four recording means for each comparator, including native E200.

\texttt{A\_networks\_24.csv} gives $Y_{00},Y_{10},Y_{01},Y_{11}$ on $Q$ for the generator and discriminator experiment. The two subscripts identify the origin of the generator and discriminator, respectively. The separate \texttt{A\_generator\_swaps.csv} isolates the speaker vector within the generator.

\begin{supptab}\centering
\caption{Network effects across the 24 targets. The marginal effect averages the two conditional contrasts. The interaction is $Y_{11}-Y_{10}-Y_{01}+Y_{00}$. The last column counts positive effects on $Q$.}
\label{tab:net24}
\begin{tabular}{@{}lrrrrr@{}}\toprule
Effect & Mean & Median & Minimum & Maximum & Positive\\\midrule
Generator & $+0.1391$ & $+0.1497$ & $-0.1203$ & $+0.3843$ & 19 \\
Discriminator & $-0.0203$ & $-0.0377$ & $-0.1523$ & $+0.1668$ & 6 \\
Interaction & $+0.0002$ & $-0.0091$ & $-0.2551$ & $+0.3769$ & 11 \\
\bottomrule\end{tabular}
\end{supptab}

\subsection{Short adaptation and full training}
\texttt{A\_bank96\_short\_vs\_native.csv} reports absolute $Q$ and $S$ by singer at 30 and 180 seconds for both starts alongside E200, E500 and the development choice. The 2,876 paired rows in \texttt{A\_validation\_pairs.csv} retain the recording and source codes for crossed resampling. Each singer contributes 29 or 30 inputs after the four self-performances are removed.

\texttt{A\_secondary\_scores.csv} adds $P$ for 75 targets on 21 recordings. On the same inputs, \texttt{A\_identity\_94.csv} gives ECAPA scores for the 94 targets whose references passed the energy check. Join the two files on both target and input codes to retain the common observations.

\subsection{Early updates and running the calculations}
\texttt{A\_early\_adaptation.csv} gives the donor policies by update count for C, E and X. A blank ECAPA score indicates a failed reference check. \texttt{A\_early\_queries.csv} preserves the input and exchange structure for the leader comparison.

From \texttt{anc/}, run \texttt{python reproduce\_tables.py} for the eight main tables and the assignment distribution, or \texttt{python stability.py} for the paired sign counts. Both use Python and NumPy. The file guide identifies the averaging units and the random streams.

\paragraph{Shared runs.}
Removing 23 donor performances from the 2,876 eligible pairs leaves 5,706 observations across two seeds. These observations and the 192 adapted checkpoints also enter the companion comparison of donor epochs. The duration study contributes 288 separate conversions to the acoustic analysis.

\clearpage
\section{Selection of the twelve donor models}\label{a-frozen}
\paragraph{Sampling frame.}
We traced the twelve initializations back to an earlier RVC experiment with 20 female and 20 male singers. Within each block we kept the four singers from the earlier pair study. We ordered the remaining sixteen by the SHA-256 digest of a fixed study prefix, seed 831001 and catalog identifier, and took the first two. This step used no quality scores. The resulting set includes eight previously studied voices. A uniform draw within this set therefore describes a specific operational shortlist.

\begin{supptab}
\caption{Donor profiles and use in T. The window count is out of 45. The last two columns give the number of recipients per donor. F is chosen by a separate two-recording calibration.}\label{tab:donor-origin}
\begin{tabular}{@{}llrrr@{}}\toprule
Singer & Inclusion & Windows & Nearest M & Fixed F\\\midrule
F001 & Prior pair & 44 & 1 & 0\\
F002 & Prior pair & 44 & 1 & 0\\
F005 & Hash order & 45 & 0 & 0\\
F012 & Prior pair & 38 & 3 & 0\\
F017 & Hash order & 45 & 5 & 0\\
F018 & Prior pair & 44 & 2 & 12\\\midrule
M001 & Prior pair & 44 & 4 & 0\\
M012 & Hash order & 43 & 1 & 0\\
M018 & Prior pair & 44 & 0 & 0\\
M021 & Prior pair & 45 & 0 & 0\\
M022 & Prior pair & 45 & 1 & 12\\
M023 & Hash order & 45 & 6 & 0\\\bottomrule
\end{tabular}
\end{supptab}

\paragraph{Recording audit.}
We checked all twelve donor vectors against the extraction records. N and T share these vectors, training runs and E200 checkpoints. Each donor profile used seconds 30--90 of the vocal stems from three distinct training works. Across the 36 stems, we found no recording asset or separation identifier shared with the 50 bank queries and no catalog work identifier shared with the four controlled queries.

\paragraph{Search.}
We averaged channels and resampled eligible windows to 44.1 kHz. We normalized each 1,000-dimensional embedding before taking the unweighted mean and normalized that mean again. The two-second tail in a target excerpt received the same weight as a four-second window. Each excerpt needed two eligible windows. For 21 bank members we reused the T support, crops and donor choice. For the remaining 75, a deterministic recording order and the signal checks in Section~\ref{app:protocol-a} selected the first three eligible recordings. The first ten-second crop began at second 45. Alternative starts were 30, 35, 40 and then 50 through 80 in five-second steps. Ties in cosine favored the lower catalog identifier. Candidate assignment used only the support and donor profiles.

\paragraph{Comparisons.}
The fixed reassignment R moved every recipient to a different donor. A uniform permutation of the observed labels allows a recipient to keep the nearest donor. Relative to G, the six-donor matrix gave mean $Q$ gains of 0.110101 under equal probabilities, 0.118817 under the observed frequencies and 0.118845 under nearest assignment. For M minus $A$, the original resampling interval was $[-0.0335,0.0359]$. The article's 32,000-draw check gave $[-0.0341,0.0359]$ with frequencies fixed at the counts in Table~\ref{tab:donor-origin}.

\clearpage
\section{Assignment rules and input controls}\label{a-protocol}
T contains 12 recipients per block. Each block has six other singers whose native E200 checkpoints supply the starting weights. The 24 recipients include 21 members of the original bank N and three from X. The calibration sessions involved seven of the 24. For T we used two training seeds, three excerpts of 10 seconds per target and four input performances. Cells sharing the same target, starting checkpoint, seed and input use the same output.

\begin{supptab}\centering
\caption{Which evidence addresses each decision? E denotes local epochs and U counts successful paired updates. The 24 recipients of the 47-candidate test differ from T. A larger candidate count also changes the identities available to the policy.}
\label{tab:studies}
\small\setlength{\tabcolsep}{4pt}
\begin{tabular}{@{}lllr@{}}\toprule
Panel & Question & Support and comparison & Inputs\\\midrule
T, 24 & Initialization & 30 s, E20, two seeds & 4\\
T, 24 & All six donors & 30 s, six starts, two seeds & 4\\
T, 24 & Continuous support & Single 30 s clip, matched updates & 4\\
T, 6 then 18 & Starting networks & Cross generator and discriminator & 4\\
Development, 6 & Donor composition & Six donors per target, 30 and 180 s & 4\\
N, 96 & Limited vs full training & 30 or 180 s, equal U and E20 & 30\\
N, 96 & Independent encoder & 5 original and 21 added recordings & 26\\
A, 24 from N & Wider search & 47 candidates, E5 to E20 & 5\\
B, 32 from N & Screened search & Six high-quality donors, U5 to U40 & 5\\
C, 31 from B & Remove screening & Same recipients, 47 candidates & 5\\
E, 39 from N & Extend C & Same settings, additional targets & 5\\
X, 41 & New recipients & 96 candidates, U5 and U10 & 4\\\bottomrule
\end{tabular}\end{supptab}

\begin{supptab}\centering\small\setlength{\tabcolsep}{5pt}
\caption{Nearest initialization minus comparator. Changes are means over the 24 target singers. The two planned SingMOS contrasts use 97.5\% composition ranges. The other rows use 95\% descriptive ranges. Counts are target-level quality wins, ties and losses.}\label{tab:main}
\begin{tabular}{lrrrrr}\toprule Comparator & SingMOS & Range & $+\,/\,0\,/\,-$ & BYOL & VPA50\\\midrule
Generic & $+0.119$ & [$+0.057$, $+0.180$] & 17/0/7 & $+0.0110$ & $+0.0008$\\
Reassigned & $-0.001$ & [$-0.071$, $+0.066$] & 14/0/10 & $+0.0125$ & $-0.0022$\\
Quality & $-0.013$ & [$-0.054$, $+0.029$] & 9/3/12 & $+0.0071$ & $+0.0048$\\
\midrule
Target E200 & $-0.119$ & [$-0.186$, $-0.048$] & 7/0/17 & $+0.0143$ & $+0.0040$\\
SoulX & $-0.380$ & [$-0.442$, $-0.318$] & 1/0/23 & $-0.0003$ & $+0.0046$\\
\bottomrule\end{tabular}\end{supptab}

We selected M by target-profile cosine and F by mean $Q$ on two calibration recordings per block. R used a fixed pseudorandom ordering to reassign every selected donor within its block. M and F coincided for three recipients and R and F for three others. The 768 policy positions therefore correspond to 720 distinct outputs. Among the 21 targets with contemporaneous G and R runs, R exceeded G by 0.124 in mean $Q$.

On the four input performances, M minus G averaged $+0.036$ in English, $+0.138$ in Japanese, $+0.277$ on the female Mandarin vocal and $+0.025$ on the male Mandarin vocal. Eight recipients gained on all four songs and two lost on all four. Section~\ref{app:Tpaired} identifies the underlying tables.

\clearpage
\section{All six candidate starts for each recipient}\label{a-matrix}
\begin{suppfig}\centering
\includegraphics[width=.995\linewidth]{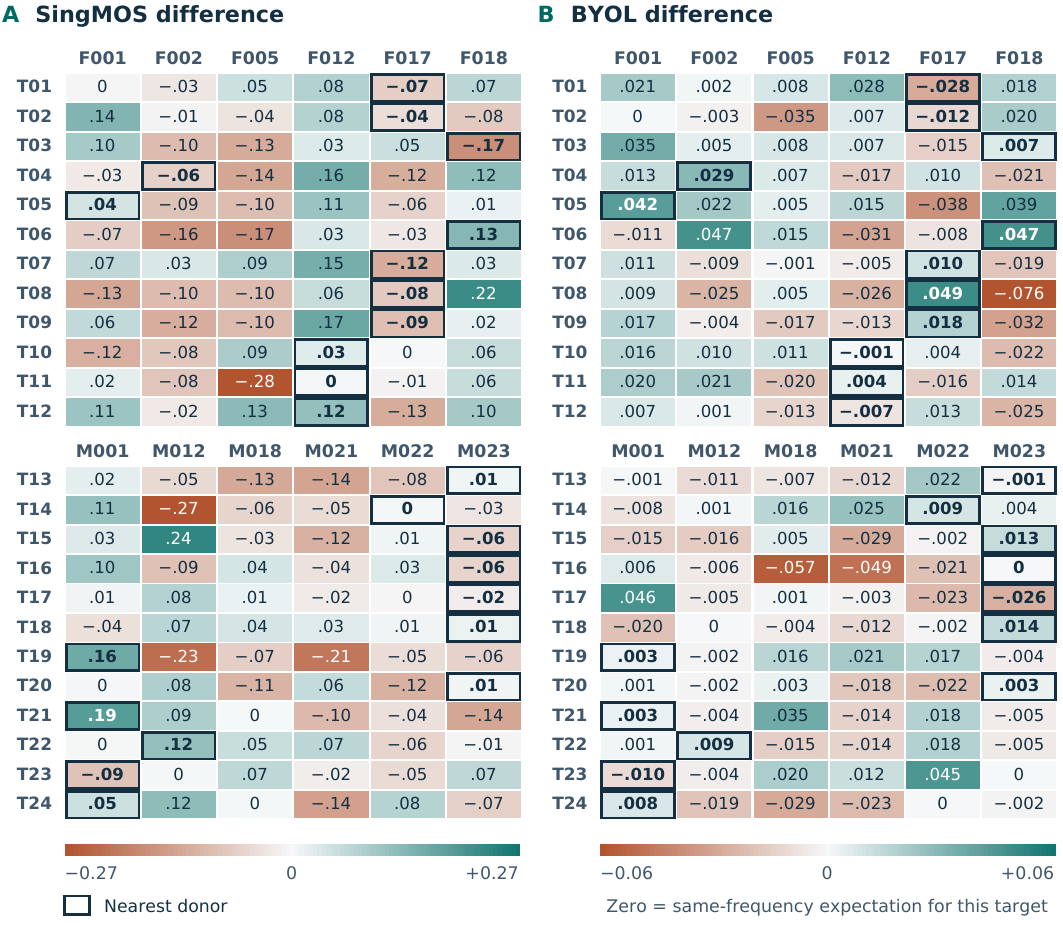}
\caption{Endpoint differences from the same-frequency expectation $A_t$. Each cell averages two seeds and four queries. Outlines mark the nearest donor. Columns change between the two 12-target blocks. Green is positive and rust negative. Color saturates at the ends of the two separate scales.}
\label{fig:complete}
\end{suppfig}

The nonzero donor counts were $(5,3,2,1,1)$ and $(6,4,1,1)$. To count all $9{,}220{,}780{,}800$ assignments we enumerated the two blocks separately, rounded each target--donor mean to $10^{-9}$ and accumulated the ranks of the other block's sums. On $Q$ alone, 50.465\% exceeded M. On $S$ alone, 2.662\% exceeded it. Only 0.997\% exceeded M on both outcomes and 47.870\% fell below it on both.

\clearpage
\section{Pairing and network effects}\label{a-weights}
\begin{supptab}\centering\small
\caption{How the allocation changes the endpoint. Each row compares the same 24 targets. $Q$ is SingMOS, $S$ is BYOL cosine. Counts refer to strict increases in target means. The first two differences sum to the third before rounding.}
\label{tab:full}
\begin{tabular}{@{}lrrrr@{}}\toprule
Contrast & $\Delta Q$ & $Q$ up & $\Delta S$ & $S$ up\\\midrule
M minus $A$ & $+0.00003$ & 13 & $+0.00753$ & 17 \\
$A$ minus $U$ & $+0.00872$ & 14 & $-0.00016$ & 13 \\
M minus $U$ & $+0.00874$ & 12 & $+0.00737$ & 14 \\
M minus F & $-0.01256$ & 9 & $+0.00714$ & 12 \\
M minus G & $+0.11884$ & 17 & $+0.01101$ & 14 \\
\bottomrule\end{tabular}
\end{supptab}

In Table~\ref{tab:full}, the change from $U$ to $A$ reweights the same six outcomes for each recipient by the observed donor frequencies. M minus $A$ then measures the gain from pairing at those frequencies.

\begin{supptab}\centering\small\setlength{\tabcolsep}{6pt}
\caption{Exploratory component swap. Quality is averaged over two seeds and four queries. Each code gives generator then discriminator initialization, with 0 for generic and 1 for nearest. The last three columns are contrasts.}\label{tab:gd}
\begin{tabular}{lrrrrrrr}\toprule Target & 00 & 10 & 01 & 11 & $G$ main & $D$ main & Interaction\\\midrule
T03 & 3.472 & 3.341 & 3.309 & 3.200 & $-0.120$ & $-0.152$ & $+0.022$\\
T04 & 2.994 & 2.923 & 2.946 & 2.968 & $-0.025$ & $-0.001$ & $+0.093$\\
T05 & 2.997 & 3.324 & 2.988 & 3.304 & $+0.322$ & $-0.014$ & $-0.010$\\
T14 & 2.946 & 3.167 & 3.238 & 3.208 & $+0.096$ & $+0.167$ & $-0.251$\\
T18 & 2.879 & 3.150 & 2.838 & 3.099 & $+0.265$ & $-0.046$ & $-0.010$\\
T23 & 3.355 & 3.577 & 3.287 & 3.340 & $+0.137$ & $-0.152$ & $-0.168$\\
\midrule
Mean & 3.107 & 3.247 & 3.101 & 3.187 & $+0.112$ & $-0.033$ & $-0.054$\\
\bottomrule\end{tabular}\end{supptab}

\begin{supptab}\centering\small\setlength{\tabcolsep}{5pt}
\caption{Quality after modifying the starting networks. All values are SingMOS. Parentheses count the number of singers with a positive difference. The last row combines both stages descriptively.}\label{tab:hybrid}
\begin{tabular}{lrrrrrr}\toprule
Cohort & 00 & 10 & 01 & 11 & $10-11$ & $10-00$\\\midrule
Discovery, 6  & 3.107 & 3.247 & 3.101 & 3.187 & $+0.060$ (4) & $+0.140$ (4)\\
Additional, 18 & 3.177 & 3.316 & 3.152 & 3.309 & $+0.007$ (11) & $+0.139$ (14)\\
\midrule
Combined, 24 & 3.160 & 3.299 & 3.140 & 3.279 & $+0.020$ (15) & $+0.139$ (18)\\
\bottomrule\end{tabular}
\end{supptab}

The six discovery recipients comprised one per block and update budget. Within each stratum we used the lowest digest of a fixed string and the target code. For the 18 additional singers, the two new hybrid arms required 72 runs and 288 conversions. The generic and matched outcomes were available when we specified the two follow-up contrasts.

\paragraph{Generator checks.}
For the 18 additional recipients, $Y_{10}-Y_{11}$ averaged $-0.0077$ and $+0.0214$ on $Q$ across the two seeds. For $Y_{10}-Y_{00}$ the corresponding changes were $+0.1483$ and $+0.1294$. The four input means for the latter were $+0.095$, $+0.097$, $+0.331$ and $+0.033$. The two contrasts changed ECAPA by $-0.0091$ and $+0.0437$ on 16 recipients with three-query coverage. A single recipient had strict coverage across all four cells and inputs. Transferring the generator body changed $Q$ by $+0.1228$ with the generic row and $+0.1193$ with the singer row. Its marginal $P$ change was $-0.2826$ $[-0.3657,-0.1981]$.

\clearpage
\section{Body and speaker-vector transfers}\label{a-swaps}
\begin{supptab}\centering\small
\caption{Component effects on the same 24 singers. $P$ denotes SQUIM-estimated PESQ. The interaction subtracts the row effect under a generic body from its effect under a singer body. Intervals resample targets within blocks.}
\label{tab:body}
\setlength{\tabcolsep}{4.2pt}
\begin{tabular}{@{}lrrrrr@{}}\toprule
Effect & $\Delta Q$ & 95\% interval & $Q$ up & $\Delta P$ & $\Delta S$\\\midrule
Generator body & $+0.1211$ & $[0.0764,0.1654]$ & 19 & $-0.2826$ & $+0.0074$ \\
Speaker row & $+0.0180$ & $[-0.0032,0.0403]$ & 14 & $+0.0103$ & $-0.0002$ \\
Interaction & $-0.0035$ & $[-0.0471,0.0400]$ & 12 & $+0.0058$ & $-0.0036$ \\
Whole generator & $+0.1390$ & $[0.0887,0.1904]$ & 18 & $-0.2723$ & $+0.0072$ \\
\bottomrule\end{tabular}
\end{supptab}

\begin{suppfig}\centering
\includegraphics[width=.965\linewidth]{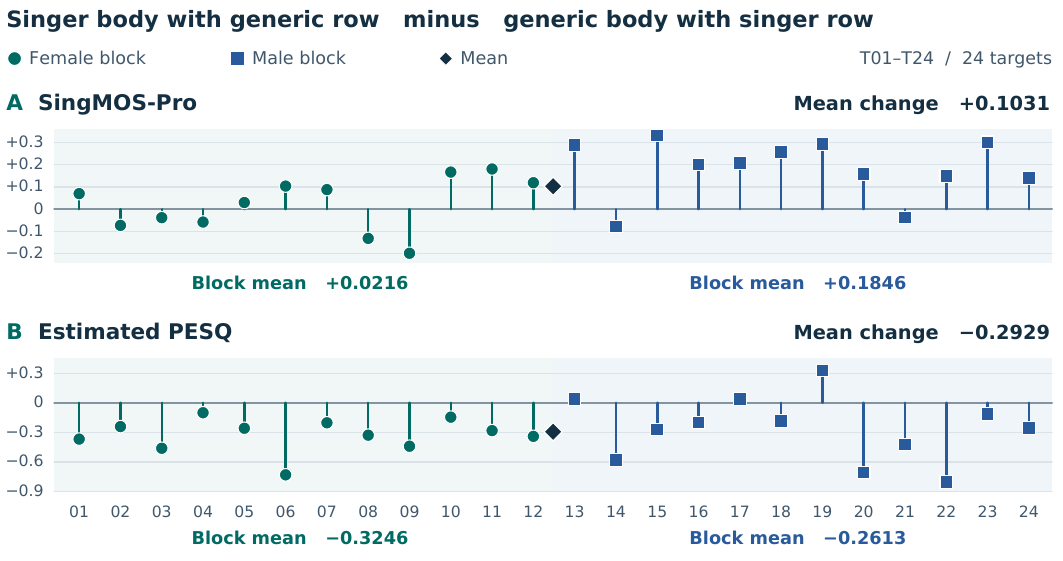}
\caption{The two hybrid initializations compared directly. Each symbol at a target ID averages the same four performances and two seeds. A positive change favors transferring the body. The diamond is the mean of all 24 targets. The vertical scales differ.}
\label{fig:offdiag}
\end{suppfig}

\begin{supptab}\centering\small
\caption{Body effect minus speaker-row effect. Paired 95\% percentile intervals use 32,000 draws within the two target blocks. The last column counts positive changes before rounding.}
\label{tab:offdiag}
\setlength{\tabcolsep}{5pt}
\begin{tabular}{@{}lrrrr@{}}\toprule
Outcome & Mean [95\% interval] & Female block & Male block & Higher\\\midrule
SingMOS-Pro & $+0.1031$ $[0.0532,0.1491]$ & $+0.0216$ & $+0.1846$ & 17 \\
Estimated PESQ & $-0.2929$ $[-0.3939,-0.1934]$ & $-0.3246$ & $-0.2613$ & 3 \\
BYOL cosine & $+0.0076$ $[-0.0010,0.0168]$ & $+0.0192$ & $-0.0039$ & 13 \\
\bottomrule\end{tabular}
\end{supptab}

For T17 we reconstructed the trajectory with the same initialization, seed and sampler. Only the complete trajectory enters the endpoint means. Relative parameter differences from the retained exports were 0.17\%, 0.37\% and 0.56\% at updates 20, 40 and 60. Omitting T17 gave body and speaker-row effects of $+0.1174$ and $+0.0188$ in $Q$.

\clearpage
\section{Residual alignment with the donor}\label{a-residual}
In a post hoc diagnostic we compared the 384 existing nearest and reassigned outputs in 192 matched pairs. Denote their unit BYOL representations by $z_M,z_R$ and the two unit donor centroids by $d_M,d_R$. A symmetric measure of alignment with the respective starting singers is
\[
 L = \tfrac12 (z_M-z_R)^\top(d_M-d_R).
\]
Expanding the product gives the mean of two own-donor minus alternative-donor cosine differences. Changing the donor may also move the output toward the target, since selection used proximity to the target. To distinguish the directions geometrically, we projected $d_M-d_R$ onto the orthogonal complement of the span of the target support, a separate target reference, and the source performance. We retained the resulting length and used the same factor of one half to obtain $L_\perp$. Both measures use the frozen BYOL encoder and four-second windows weighted by their usable duration. The recomputed target cosines agreed with the original scores within $1.3\times 10^{-7}$.

The target mean of $L$ was 0.00967 (SD 0.01252). The mean of $L_\perp$ was 0.00759 (SD 0.00958), positive for 20 of 24 singers, with seed means of 0.00762 and 0.00757. The residual mean was positive on all four queries, ranging from 0.00128 to 0.01195. Removing any one singer left a mean between 0.00686 and 0.00880. Conversely, projecting the target reference off both donor directions left a positive mean output difference along the residual target direction ($+0.00970$). These are unnormalized projections.

\begin{suppfig}
\centering\includegraphics[width=\linewidth]{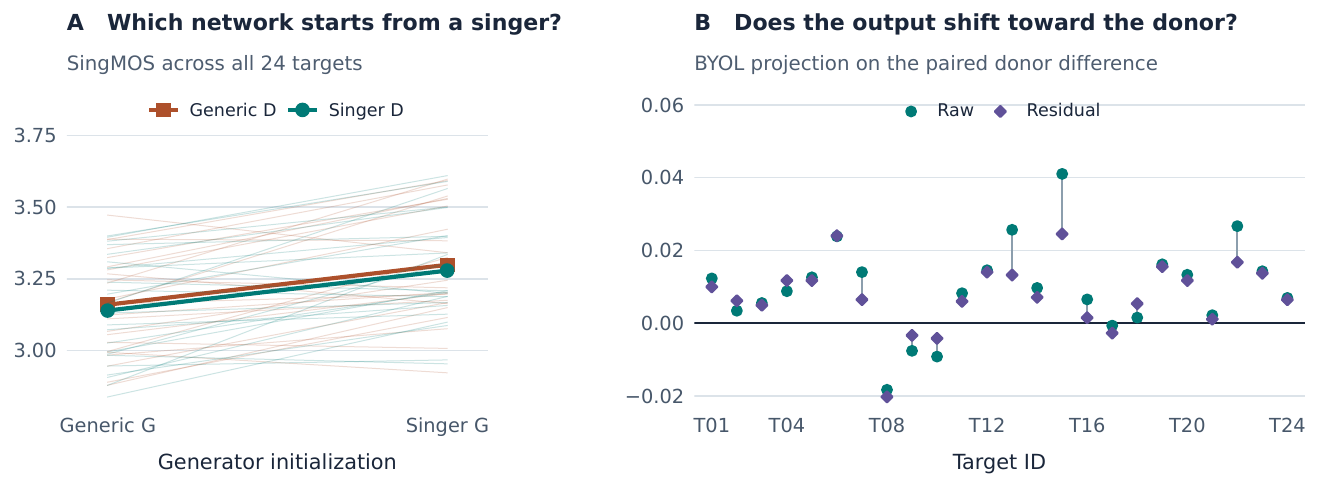}
\caption{Two checks on initialization. In panel A, thin lines connect runs for one target, averaging both seeds and four songs. Heavy lines connect means at each discriminator start. In panel B, each pair of markers gives raw and projected donor alignment for a target. The gray segment joins the two estimates.}
\label{fig:mechanism}
\end{suppfig}

The residual projections are consistent with alignment to both the target and the starting singer. Recording conditions and vocal style could contribute to that alignment even if listeners could not identify the donor.

\clearpage
\section{Continuous support and feature retrieval}\label{a-cont}
We used one 30-second passage for adaptation and its three adjacent ten-second regions for search. To match the update count on three separate works, the runs required 10--40 local epochs. F minus G averaged $+0.1877$ on $Q$ $[0.1307,0.2451]$ and $+0.0006$ on $S$ $[-0.0100,0.0117]$. Switching from three works to one passage changed $Q$ by $+0.0330$ for F and $-0.0233$ for G. The difference was $+0.0563$ $[-0.0135,0.1299]$.

\begin{suppfig}\centering
\includegraphics[width=0.76\linewidth]{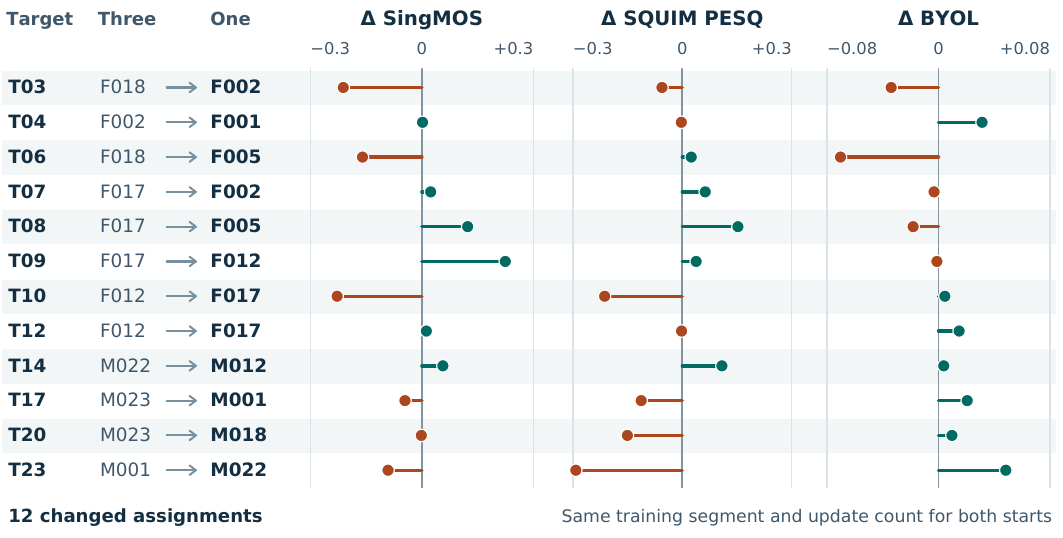}
\caption{The 12 targets whose nearest donor changed. Columns show donor IDs from the three-work and one-work profiles. Bars compare the new assignment with the previous one, both adapted on the same continuous recording. The other 12 targets contribute exact zeros. Each score has its own scale.}
\label{fig:reroute}
\end{suppfig}

\begin{supptab}\centering\small
\caption{Fixed singer minus generic, three-work support. Every row retains 24 targets. Pairs count target--recording combinations with both seeds. Opposite counts targets for which the two mean score changes have different signs.}
\label{tab:mask}
\setlength{\tabcolsep}{6pt}
\begin{tabular}{@{}lrrrr@{}}\toprule
Input mask & Pairs & $\Delta Q$ & $\Delta P$ & Opposite\\\midrule
All four inputs & 96 & $+0.1314$ & $-0.2815$ & 18 \\
Without Q4 & 72 & $+0.1711$ & $-0.2952$ & 18 \\
All ten windows usable & 74 & $+0.1687$ & $-0.2945$ & 18 \\
Q1, English & 24 & $+0.0768$ & $-0.3164$ & 17 \\
Q2, Japanese & 24 & $+0.1885$ & $-0.1027$ & 14 \\
Q3, Mandarin & 24 & $+0.2480$ & $-0.4666$ & 18 \\
Q4, Mandarin & 24 & $+0.0123$ & $-0.2401$ & 13 \\
\bottomrule\end{tabular}
\end{supptab}

\subsection{Retrieving target features at inference}
For each of 24 targets we indexed the 768-dimensional frames of the 30-second training sample by squared Euclidean distance. At inference, RVC retrieves eight neighbors and weights them by the inverse square of the returned distances. We mixed the interpolated feature and query frame equally. The 96 paired conversions used the same input, nearest-donor E20 weights, transposition, normalization and seed. Seven targets gained on both $Q$ and $S$ and five lost on both.

\begin{supptab}\centering
\caption{Mixing rate 0.5 minus rate 0 at fixed weights. Each row requires complete four-song coverage for the stated metric. Intervals condition on this training seed and these queries.}
\label{tab:feature-mix}
\small\setlength{\tabcolsep}{4pt}
\begin{tabular}{@{}lrrrrr@{}}\toprule
Outcome & Targets & Change & 95\% interval & Higher & Lower \\\midrule
SingMOS & 24 & $+0.0304$ & $[-0.0025, 0.0635]$ & 16 & 8 \\
BYOL & 24 & $+0.0011$ & $[-0.0030, 0.0054]$ & 10 & 14 \\
Active ECAPA & 24 & $+0.0111$ & $[0.0018, 0.0200]$ & 16 & 8 \\
Strict ECAPA & 7 & $+0.0091$ & $[0.0056, 0.0124]$ & 6 & 1 \\
VPA50 & 24 & $-0.0001$ & $[-0.0017, 0.0016]$ & 12 & 12 \\
\bottomrule\end{tabular}
\end{supptab}

\clearpage
\section{Sensitivity to the identity reference}\label{app:reference-more}
\begin{suppfig}\centering
\includegraphics[width=0.86\linewidth]{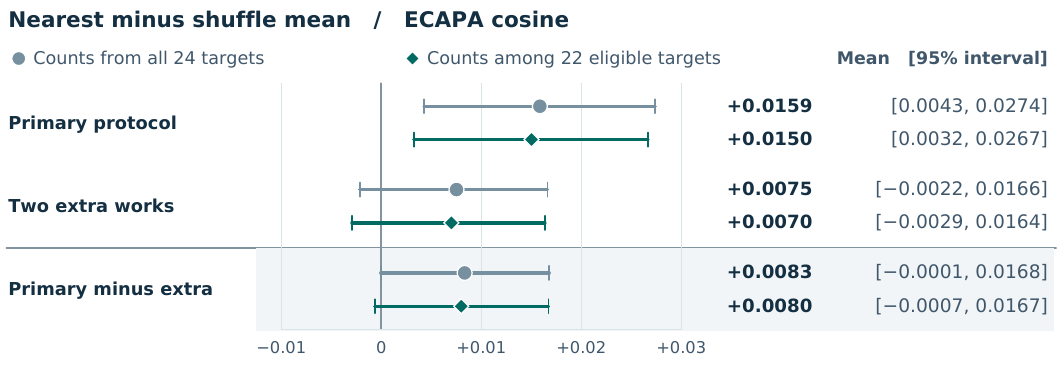}
\caption{Sensitivity of the matching increment to the reference procedure. All estimates use the same 22 targets. The two symbols indicate whose assignments determine the donor frequencies. The bottom row directly compares the two reference procedures within each target.}
\label{fig:pairedref}
\end{suppfig}

\paragraph{Agreement between different reference songs.}
For a converted vocal $x$, define $I(x)$ as the mean ECAPA cosine against the two additional reference recordings of its target. We also compute $I(x)-\cos(x,\text{source})$, using the same encoder and active windows. All differences in the last two columns of Table~\ref{tab:margin} are paired on the same 23 singers. We require both seeds on all four inputs and both reference works. For R3 alone, the 23-target M-minus-$A$ difference was $+0.0038$. Using the alternative 60--80 s excerpt of the T15 song after the first window failed brought coverage to 24 and gave $+0.0052$. R4 alone gave $+0.0088$ on 24.

\begin{supptab}\centering\small
\caption{Sensitivity to reference choice. $P$ uses all 24 singers. $I$ and Margin use two additional target works and exclude T15. Single denotes one continuous support segment. Requery changes the donor while keeping that segment fixed.}
\label{tab:margin}
\begin{tabular}{@{}lrrr@{}}\toprule
Contrast & $\Delta P$ & $\Delta I$ & $\Delta$Margin\\\midrule
F minus G & $-0.2815$ & $+0.0353$ & $+0.0071$ \\
M minus G & $-0.2721$ & $+0.0310$ & $+0.0043$ \\
M minus $A$ & $-0.0076$ & $+0.0059$ & $+0.0088$ \\
M minus F & $+0.0093$ & $-0.0043$ & $-0.0028$ \\
Generator body & $-0.2826$ & $+0.0201$ & $-0.0093$ \\
Speaker row & $+0.0103$ & $+0.0052$ & $+0.0088$ \\
Single, F minus G & $-0.3146$ & $+0.0535$ & $+0.0241$ \\
Requery & $-0.0184$ & $-0.0033$ & $-0.0089$ \\
\bottomrule\end{tabular}\end{supptab}

\paragraph{How many inputs favor the same assignment?}
Of 96 target--query averages, M increased both $Q$ and $S$ over $A$ for 28. The target means increased together for 10 of 24 singers. Against F, the analogous counts were 17 of 96 pairs and four of 24 target means. For M versus $A$, removing the recipients of one donor at a time and recomputing frequencies left block-specific $\Delta S$ in $[0.0083,0.0167]$ and $[0.0008,0.0032]$. These are sensitivity checks on retained recipients. They differ from asking how retrieval would behave if that donor disappeared.

\paragraph{Reference dependence of assignment ranks.}
Among the count-preserving allocations in Section~\ref{a-matrix}, 1.920\% exceeded M on both SingMOS and R4 ECAPA. With SQUIM and BYOL the proportion was 1.738\%. The endpoints use correlated measurements from the same 24 recipients. These comparisons illustrate how the choice of measures changes the reference distribution.

\paragraph{Scoring protocol.}
We used the TorchAudio 2.4.1 SQUIM Objective bundle. Its other two outputs for F versus G changed by $-0.0372$ estimated STOI and $-3.345$ dB estimated SI-SDR. All three estimates share one model. They provide no independent votes on the direction of perceived quality.

\clearpage
\section{Full training and matched update budgets}\label{a-24}
\begin{supptab}\centering\small\setlength{\tabcolsep}{5pt}
\caption{Differences from the target's native E200. Each mean is across the same 24 singers and four queries. Counts in parentheses show how many target means increased. The last column counts increases on both axes for the same target. The matched-update rows use the E20 update count for 30 seconds.}\label{tab:native}
\begin{tabular}{@{}llrrr@{}}\toprule
Initialization & Target support and stop & $\Delta$SingMOS & $\Delta$BYOL & Both\\\midrule
Generic & 30 s, E20 & $-0.2382$ (1) & $+0.0033$ (12) & 1\\
Nearest & 30 s, E20 & $-0.1194$ (7) & $+0.0143$ (16) & 6\\
Fixed quality & 30 s, E20 & $-0.1068$ (6) & $+0.0072$ (15) & 5\\
Reassigned & 30 s, E20 & $-0.1180$ (7) & $+0.0018$ (13) & 4\\
\midrule
Nearest & 180 s, matched updates & $-0.1707$ (3) & $+0.0072$ (15) & 2\\
Nearest & 180 s, E20 & $-0.1436$ (5) & $+0.0044$ (11) & 2\\
Fixed quality & 180 s, matched updates & $-0.1699$ (2) & $+0.0025$ (11) & 1\\
Fixed quality & 180 s, E20 & $-0.1489$ (5) & $-0.0006$ (11) & 2\\
\bottomrule\end{tabular}
\end{supptab}

Absolute $Q$ averaged 3.3981 for the native model, 3.1599 for the generic start and 3.2787 for the nearest start. Each input uses the same target-specific pitch shift across models. The native comparison includes differences in support and training budget.

For each of 24 targets, the 180-second set extended the three ten-second excerpts to 60 seconds each within the same works. We kept the starting checkpoint fixed across durations and chose the donor using only the original 30 seconds. We evaluated the longer run first at the shorter run's E20 update count and again at its own E20.

The original plan averaged the nearest and fixed quality policies, retaining shared outputs in both. Both co-primary outcomes, SingMOS and ECAPA, required complete scores on all 1,152 policy cells. Only 945 had ECAPA scores, leaving six targets with complete coverage for the two-policy comparison at matched updates. We therefore report the fully observed outcomes descriptively and keep BYOL secondary.

\begin{supptab}\centering\small
\caption{Support and exposure checks on the same 24 targets, averaging the two frozen donor rules. $U_{30}$ is a singer's successful update count at 30 s, E20. Increases count positive target-level differences for SingMOS.}\label{tab:bridge}
\begin{tabular}{@{}lrrrr@{}}\toprule
Comparison & SingMOS & Up & BYOL & VPA50\\\midrule
180 s minus 30 s at $U_{30}$ & $-0.0572$ & 8 & $-0.0059$ & $+0.0061$\\
180 s at E20 minus 180 s at $U_{30}$ & $+0.0240$ & 13 & $-0.0030$ & $-0.0038$\\
180 s minus 30 s at E20 & $-0.0332$ & 9 & $-0.0088$ & $+0.0024$\\
\bottomrule\end{tabular}
\end{supptab}

At the same number of successful updates per target, the longer excerpts yielded lower mean predicted quality. Continuing to E20 recovered part of the loss relative to the shorter run (Table~\ref{tab:native}). The sampled windows, frames per update and elapsed time could still differ.

\paragraph{Active-window sensitivity.}
The 1,152 cells represent 1,080 distinct outputs. The 207 missing cells trace to 201 outputs with insufficient activity in either the reference (96) or the conversion (105). For a sensitivity check we retained all available strict scores and evaluated the missing cases on valid speech-encoder windows, reusing 68 measurements and adding 133. Under this relaxed rule the mean ECAPA change across all 24 targets was $+0.0005$ at matched updates and a further $+0.0123$ on continuing to E20.

\clearpage
\section{Support duration in the 96-singer bank}\label{a-bank}
\begin{supptab}
\centering\small
\caption{Components of the support-duration contrast. H denotes the historical
nearest-singer start and G the generic start. A uses 30 seconds at E20. B uses
180 seconds at A's update count. C uses 180 seconds at E20. $Q$ is the
SingMOS-Pro prediction and $S$ the BYOL reference cosine. Up counts strict
increases among 96 recipients. The final three rows are differences of paired effects. No independent ECAPA scores were required for this table.}
\label{tab:matched96}
\setlength{\tabcolsep}{4.0pt}
\begin{tabular}{@{}lrrrrr@{}}
\toprule
Contrast & $\Delta Q$ & 95\% interval in $Q$ & $Q$ up & $\Delta S$ & $S$ up\\
\midrule
H, B minus A & $-0.0320$ & $[-0.0632, -0.0009]$ & 39 & $-0.0061$ & 49 \\
H, C minus B & $+0.0315$ & $[0.0136, 0.0500]$ & 61 & $+0.0029$ & 56 \\
H, C minus A & $-0.0005$ & $[-0.0300, 0.0289]$ & 45 & $-0.0032$ & 45 \\
\midrule
G, B minus A & $-0.0361$ & $[-0.0747, 0.0024]$ & 41 & $-0.0030$ & 44 \\
G, C minus B & $+0.1343$ & $[0.1063, 0.1638]$ & 84 & $-0.0054$ & 41 \\
G, C minus A & $+0.0981$ & $[0.0580, 0.1396]$ & 70 & $-0.0084$ & 43 \\
\midrule
H minus G at A & $+0.2302$ & $[0.1456, 0.3111]$ & 87 & $-0.0087$ & 42 \\
H minus G at B & $+0.2343$ & $[0.1557, 0.3097]$ & 91 & $-0.0118$ & 39 \\
H minus G at C & $+0.1315$ & $[0.0582, 0.1985]$ & 75 & $-0.0034$ & 47 \\
\midrule
H minus G, change A to B & $+0.0041$ & $[-0.0306, 0.0393]$ & 44 & $-0.0031$ & 43 \\
H minus G, change B to C & $-0.1028$ & $[-0.1354, -0.0709]$ & 19 & $+0.0083$ & 56 \\
H minus G, change A to C & $-0.0986$ & $[-0.1416, -0.0569]$ & 30 & $+0.0052$ & 51 \\
\bottomrule
\end{tabular}
\end{supptab}

The 30-second and 180-second sets use nested windows of the same works. The two 180-second evaluations refer to a single trajectory. Excluding four self-performances and 23 donor performances left 2,853 paired cells. The intervals use 30,000 paired draws over targets within blocks and over source singers, with the assignments and seeds fixed.

Table~\ref{tab:balance} includes all 96 targets, 48 female and 48 male. Giving the two blocks equal weight therefore yields the same overall mean as weighting singers equally.

\begin{supptab}\centering
\caption{Absolute outcomes on the completed short-run cohort. All denotes the pooled singer mean. Equal denotes the balanced estimate. F and M refer to the recorded blocks. Each paired baseline uses the same eligible songs.}
\label{tab:balance}
\small\setlength{\tabcolsep}{3.0pt}
\begin{tabular}{@{}lrrrrrrrr@{}}\toprule
&\multicolumn{4}{c}{SingMOS}&\multicolumn{4}{c}{BYOL cosine}\\
\cmidrule(lr){2-5}\cmidrule(lr){6-9}
Start & F & M & All & Equal & F & M & All & Equal\\\midrule
Generic, 30 s & 3.2538 & 3.1886 & 3.2212 & 3.2212 & 0.7032 & 0.6467 & 0.6750 & 0.6750 \\
Matched, 30 s & 3.4348 & 3.4690 & 3.4519 & 3.4519 & 0.7020 & 0.6308 & 0.6664 & 0.6664 \\
Generic, 180 s & 3.3719 & 3.2677 & 3.3198 & 3.3198 & 0.7026 & 0.6307 & 0.6667 & 0.6667 \\
Matched, 180 s & 3.4383 & 3.4649 & 3.4516 & 3.4516 & 0.6938 & 0.6328 & 0.6633 & 0.6633 \\
Native E200 & 3.6103 & 3.5823 & 3.5963 & 3.5963 & 0.7018 & 0.6341 & 0.6680 & 0.6680 \\
\bottomrule\end{tabular}
\end{supptab}

At 30 seconds the matched start outscored the generic start by 0.1811 points in the female block and 0.2804 in the male block. The combined difference was $+0.2307$ $[0.1456, 0.3115]$, ranging from $+0.2097$ to $+0.2587$ when we omitted one source singer at a time. The differences from native E200 were $-0.1444$ SingMOS $[-0.1904, -0.1013]$ and $-0.0016$ BYOL $[-0.0128, 0.0096]$.

\clearpage
\section{Identity and pitch on common inputs}\label{a-wide}
\begin{supptab}\centering
\caption{Paired means on the 21 additional recordings. The 95\% intervals resample recipients within blocks and source performers. The last column counts recipients who gained on both predicted quality and ECAPA. Quality and BYOL use 96 targets. Strict ECAPA and joint counts use 94.}
\label{tab:wide}
\small\setlength{\tabcolsep}{3.4pt}
\begin{tabular}{@{}llrrrr@{}}\toprule
Support & Pair & SingMOS & ECAPA & BYOL & Both\\\midrule
30 s & H $-$ G & $+.225\ [.128,.323]$ & $+.0301\ [.0201,.0401]$ & $-.0107$ & 59\\
& H $-$ N & $-.143\ [-.192,-.098]$ & $-.0518\ [-.0638,-.0398]$ & $-.0024$ & 5\\
& G $-$ N & $-.368\ [-.472,-.269]$ & $-.0819\ [-.0967,-.0669]$ & $+.0084$ & 2\\\midrule
180 s & H $-$ G & $+.130\ [.042,.210]$ & $+.0138\ [.0066,.0209]$ & $-.0037$ & 56\\
& H $-$ N & $-.144\ [-.188,-.105]$ & $-.0210\ [-.0299,-.0120]$ & $-.0061$ & 9\\
& G $-$ N & $-.274\ [-.357,-.189]$ & $-.0348\ [-.0460,-.0230]$ & $-.0024$ & 2\\
\bottomrule\end{tabular}
\end{supptab}

For this block-weighted analysis, the 21 recordings include four 20-second, thirteen 30-second and four 40-second excerpts from 13 performers. The original five recordings and these 21 contribute 4,320 and 18,144 measurements, respectively. Two low-energy references left 21,996 eligible ECAPA cells out of 22,464. We paired both seeds, averaged recordings within targets and then weighted blocks equally. The intervals use 20,000 resamples.

For the 24 singers in T we compared M with one particular permutation R and with the average $A$ over assignments. The network controls use the same singers.

\begin{supptab}
\caption{Changes in $Q$ at epoch 20. The two seed columns average the same four recordings and 24 singers. SD is the sample standard deviation of the singer means.}
\label{tab:a-repeat}
\setlength{\tabcolsep}{6pt}
\begin{tabular}{@{}lrrrrrrr@{}}\toprule
Contrast & Mean & SD & Median & Seed 1 & Seed 2 & Female & Male\\\midrule
M minus G & $+.1188$ & .1552 & $+.1420$ & $+.137$ & $+.101$ & $+.050$ & $+.187$\\
M minus R & $-.0014$ & .1543 & $+.0196$ & $+.0184$ & $-.0212$ & $-.0233$ & $+.0204$\\\bottomrule
\end{tabular}
\end{supptab}

The means for G, M, R and F were 3.160, 3.279, 3.280 and 3.291. M gained on R for 14 singers. T21 gained 0.326 and T15 lost 0.298. The difference in donor calibration scores correlated with the difference in the final score ($r=0.455$). The correlation for the corresponding change in input cosine was $-0.147$, or $-0.112$ after linear adjustment for calibration quality. M minus F averaged $-0.0126$. Against G, M improved on both $Q$ and $S$ for ten singers, only $Q$ for seven, only $S$ for four and neither for three.

\begin{supptab}
\caption{Complete cases on three inputs. We set the common mask after examining strict coverage. The same 22 targets, three recordings and two seeds contribute to each row.}
\label{tab:a-common}
\setlength{\tabcolsep}{10pt}
\begin{tabular}{@{}lrrr@{}}\toprule
Nearest minus comparator & $\Delta Q$ & $\Delta S$ & $\Delta$ECAPA\\\midrule
Generic & $+.1567$ & $+.0128$ & $+.0530$\\
Reassigned & $+.0170$ & $+.0116$ & $+.0242$\\
Fixed donor & $-.0109$ & $+.0037$ & $-.0007$\\
Native E200 & $-.1152$ & $+.0144$ & $-.0330$\\\bottomrule
\end{tabular}
\end{supptab}

Strict ECAPA covered 67 of 96 input pairs for M against G, and 73 for M against R. Requiring all four recordings left one and seven singers, respectively. Six had four-song coverage against E200. Among the 22 above, five improved on ECAPA over E200. A different set of five improved on both $Q$ and $S$.

\clearpage
\section{Recording history, support and training time}\label{app:sensitivity}
\paragraph{Recording history.}
We excluded nine of the 30 validation recordings previously used for training, calibration or evaluation. After removing performances by the target or assigned donor in every arm, the 21 remaining recordings yielded 1,989 eligible pairs. The 30-second start from a nearby singer gained 0.225 SingMOS points over generic pretraining. The gain was 0.240 among the 54 targets outside the prior 24, the 16-singer duration study and the donor bank. This narrower set omits some language labels from the primary panel.

\paragraph{Support and update budget.}
With a matched start, increasing support from 30 to 180 seconds at E20 changed predicted quality by $-0.0003$ $[-0.030, 0.029]$ and similarity by $-0.0031$ $[-0.0122, 0.0056]$. This contrast changes the amount of audio and computation together. Table~\ref{tab:matched96} holds the update count fixed on a common set of recordings.

\paragraph{Resource accounting.}
The table uses newly trained matched-start runs only. Each value is a median across per-target averages over seeds. The audio fraction compares selected support to the gross duration of the target's separated training stems. The update fraction compares successful short-run update pairs with the native E200 batch attempts in the restored state. This denominator can include skipped updates.

\begin{supptab}\centering\small
\caption{Observed training records for newly executed matched runs. Time includes checkpoint saves and uploads. It excludes query preparation, model retrieval, queueing, conversion and machine evaluation.}
\setlength{\tabcolsep}{5pt}
\begin{tabular}{lrrrrr}\toprule
Support & Targets & Audio (\%) & Updates (\%) & Time (s) & Save share (\%) \\\midrule
30 s & 75 & 1.52 & 0.49 & 140.9 & 71.4 \\
180 s & 75 & 9.10 & 1.45 & 299.0 & 64.5 \\\bottomrule
\end{tabular}
\label{tab:resource}
\end{supptab}

The ratios describe support and update counts. To estimate latency or cost, both routes would need comparable hardware, preprocessing and checkpoint schedules, with the one-time cost of training the bank accounted for separately.

\paragraph{Training records.}
The controlled experiments yielded 3,760 distinct outputs. Completing the matrix used 156 training runs, the generator swaps 96, the continuous excerpt 96 and the revised retrieval on that excerpt 64. The 412 completed runs took 24,520 update pairs and 15.82 L4 hours. Saving and transfer accounted for 72.0\% of that time. We count completed runs only, excluding preprocessing, evaluation and a 170.4-second interrupted attempt. Of 1,648 conversions in these four experiments, 364 lacked strict ECAPA scores.

\paragraph{Common targets.}
For the 21 members of T in the bank, 615 pairs were eligible. At 30 seconds and E20 the nearest start changed $Q$ by $-0.0538$ (six gains) and $S$ by $+0.0023$ (nine) against the fixed donor. Against reassignment the changes were $-0.0027$ (11) and $+0.0118$ (16). Restricting the roster changes donor frequencies.

\clearpage
\section{Target coverage and native comparisons}\label{a-benchmarks}
\begin{supptab}
\caption{Paired differences at the original evaluation settings. Brackets give descriptive 95\% intervals. In the second row we express the speech score difference as a signed change.}
\label{tab:a-other}
\setlength{\tabcolsep}{5pt}
\begin{tabular}{@{}llrr@{}}\toprule
Panel & Contrast & Change & Interval\\\midrule
T, $Q$ & Uniform minus generic & $+.1101$ & $[+.0765,+.1435]$\\
T, $P$ & Uniform minus generic & $-.2657$ & $[-.3343,-.2022]$\\
T, $Q$ & Fixed minus uniform & $+.0213$ & $[-.0105,+.0533]$\\
T, $Q$ & Fixed minus generic & $+.1314$ & $[+.0786,+.1763]$\\
T, $P$ & Fixed minus generic & $-.2815$ & $[-.3730,-.1941]$\\
T, $Q$ & Nearest minus native E200 & $-.1194$ & $[-.1862,-.0477]$\\
T, $S$ & Nearest minus native E200 & $+.0143$ & $[+.0009,+.0280]$\\\midrule
75 singers, $S$ & H minus G & $-.0124$ & $[-.0282,+.0016]$\\
75 singers, $S$ & H minus E200 & $+.0001$ & $[-.0125,+.0129]$\\
73 singers, ECAPA & H minus G & $+.0305$ & $[+.0187,+.0422]$\\
73 singers, ECAPA & H minus E200 & $-.0530$ & $[-.0668,-.0394]$\\\bottomrule
\end{tabular}
\end{supptab}

\paragraph{Controlled comparisons.}
The differences in $Q$ between the nearest donor and the frequency-preserving expectation ranged from $-0.1732$ to $+0.1910$. For F minus G the two seeds gave $(\Delta Q,\Delta P)$ of $(+0.130,-0.329)$ and $(+0.133,-0.234)$. The two blocks gave $(+0.126,-0.276)$ and $(+0.137,-0.287)$. Leaving out one input at a time gave $+0.0925$ to $+0.1711$ on $Q$ and $-0.3410$ to $-0.2197$ on $P$. With a single continuous support excerpt 20 of 24 gained on $Q$ and lost on $P$.

Relative to E200, F lost 0.1068 on $Q$ and 0.1509 on $P$. Both predictors favored E200 on 15 singers and disagreed on seven. For E200 versus G, the changes were $+0.2382$ and $-0.1305$. The nearest start's four $Q$ differences from native training were $-0.166$, $-0.058$, $-0.143$ and $-0.110$. Native training in T used a median 35.02 minutes of stems and 11,722 seconds on an A100. The L4 short runs used a different timer.

\paragraph{Common samples.}
On the central ten seconds F minus M gave $+0.0116$ $[-0.0398,0.0636]$ on $Q$ and $+0.0087$ $[-0.0890,0.1116]$ on $P$. Splitting that span gave $-0.2994$ $[-0.3797,-0.2221]$ on $P$ for M minus G. The combined edit reduced the envelope gap from 3.27 to 0.68 dB and the spectral separation to 0.80 dB.

\paragraph{Bank comparisons.}
Across N the 30-second runs took 40--100 updates, with a median of 60 and a median ratio to native batch attempts of 0.48\%. Table~\ref{tab:resource} covers the new runs for 75 targets. In the 75-singer comparison the Spearman correlation between changes in $Q$ and $P$ for H minus G was 0.457. To check whether small changes drove the disagreement, we retained 1,294 pairs with absolute differences of at least 0.05 on each scale. The signs differed for 954 of them.

\paragraph{Independent identity scores.}
On five predetermined recordings, one per language, we compared the nine conditions on 96 targets. Both seeds had to be available. The strict ECAPA rule excluded incomplete energy coverage. On the 94 common targets, H at 30 seconds differed from E200 by $+0.0012$ in BYOL and $-0.0511$ in ECAPA. The signs disagreed for 54 singers and eight gained on both measures.

\begin{supptab}\centering\small
\caption{Matched start minus the specified comparator. The two $n$ columns count eligible target--recording pairs. Means give each available target equal weight.}
\label{tab:Naux}
\setlength{\tabcolsep}{5pt}
\begin{tabular}{lrrrrr}\toprule Contrast & $n$ strict & ECAPA & $n$ active & Active ECAPA & VPA50 \\\midrule
30 s vs generic & 470 & $+0.0383$ & 475 & $+0.0376$ & $-0.0018$ \\
30 s vs E200 & 470 & $-0.0511$ & 475 & $-0.0515$ & $+0.0041$ \\
180 s vs generic & 470 & $+0.0223$ & 475 & $+0.0226$ & $0.0000$ \\
180 s vs E200 & 470 & $-0.0224$ & 475 & $-0.0223$ & $+0.0058$ \\
\bottomrule\end{tabular}\end{supptab}

\clearpage
\section{Candidate count and query composition}\label{sec:bank-count}
We ranked the 47 other singers in each recorded group by BYOL cosine to the target's 30-second profile. Let $r$ denote a candidate's rank among $M$ options. A uniform subset of $k$ contains that singer as the winner if its other members all have lower ranks. The exact probability is
\[
 w_r(k)={\binom{M-r}{k-1}}\big/{\binom{M}{k}} .
\]
We used these weights to average ECAPA cosine on separate recordings over possible subsets, then averaged over targets. The analysis uses 4,512 directed pairs before adaptation.

\begin{suppfig}
\centering\includegraphics[width=.98\linewidth]{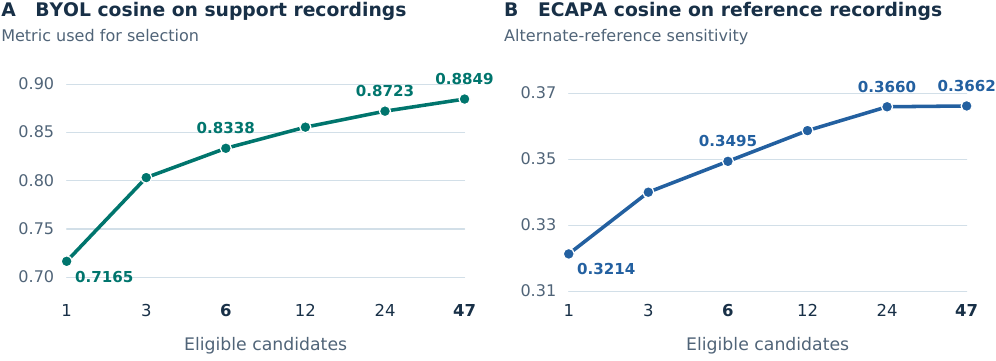}
\caption{Expected scores of the highest-ranked candidate at six bank sizes. Panel A uses the search representation. Panel B uses a different encoder on other recordings and includes the two previously screened alternate references. The panels use different vertical scales.}
\label{fig:bank-sizes}
\end{suppfig}

Two original references failed the energy screen. In the 48-singer group with complete coverage, going from six to 47 candidates raised ECAPA by 0.0063. For a second analysis we kept the rankings fixed and replaced the two references with previously identified 20-second windows. Across 96 targets the mean gain was 0.0511 in BYOL and 0.0168 in ECAPA, with 61 ECAPA increases. The change from 24 to 47 was 0.00025 $[-0.0100,0.0104]$ in ECAPA. These target-resampling intervals condition on the bank.

\paragraph{Agreement across excerpts.}
We compared two disjoint halves of three 60-second recordings per person. Each half permits three individual 30-second choices and 27 combinations of three ten-second blocks from different works. The energy criterion held for 5,709 of 5,760 combinations. The 80 singers with complete coverage form the balanced panel.

Among 47 candidates the two halves returned the same donor in 38.3\% of single-work comparisons and 31.8\% of three-work comparisons. Although agreement fell by 6.6 percentage points $[-14.7,1.8]$, three works increased mean alternate-reference ECAPA by 0.0112 $[0.0041,0.0184]$. The gain was 0.0124 in the 66-target subset with complete original references.

With the original twelve donors, one ten-second block reproduced the full choice in 185 of 288 cases and two blocks did so in 228. The corresponding counts in the 47-candidate bank were 84 and 150. These checks share material with the full query and vary the available models as well as the size of the bank.

\clearpage
\section{Assignment among 47 eligible donors}\label{sec:big}
In T, two male donors accounted for ten of twelve assignments and two female donors for eight of twelve. The inverse sum of squared shares was 2.67 and 3.60, respectively. The observed pairing contrast therefore depends heavily on a few starting models.

We used three 10-second excerpts per profile to rank the 47 other singers in each recipient's block of the 96-singer bank. Section~\ref{sec:bank-count} evaluates those rankings before adaptation. Here we compare the resulting conversions after training.

\paragraph{Assignment before measuring transfer.}
We drew twelve targets in each block from the 96-person panel, excluding T and the 16-target cohort in our companion study, the original donor roster and the two fixed calibration winners. We required a previously prepared 30-second sample and sorted candidates by a deterministic hash of their coded identities. We call this subset of N panel A. We assigned (i) the highest BYOL cosine among 47 eligible donors, (ii) a within-block random derangement preserving each chosen donor's frequency and excluding self, and (iii) the checkpoint with the highest mean E200 development SingMOS in that block. Nine distinct donors were selected in the female block and eleven in the male block.

We used one fixed training seed, the same target preparation and 20 epochs for each start, then five predesignated 30-second source performances. Four starts were already in the original study, leaving 68 additional training runs. Every assignment has all five inputs. The earlier scores and the retrieval-only analysis were visible before designing this extension.
\begin{supptab}\centering
\caption{Nearest of 47 minus the specified assignment. We resampled targets within each block while holding the assignment fixed. The final range drops one song at a time. Only complete target panels enter a row.}
\label{tab:large-pool}
\small\setlength{\tabcolsep}{3pt}
\begin{tabular}{@{}llrrrr@{}}\toprule
Comparator & Outcome & Change & 95\% interval & Up & Omit one song \\\midrule
Reassigned & SingMOS & $-0.0198$ & $[-0.0807, 0.0456]$ & 11 & -0.0304 to -0.0021 \\
Reassigned & BYOL & $+0.0030$ & $[-0.0159, 0.0207]$ & 13 & 0.0000 to 0.0064 \\
Reassigned & Strict ECAPA & $+0.0142$ & $[-0.0020, 0.0312]$ & 16 & 0.0099 to 0.0170 \\
Fixed quality & SingMOS & $-0.0839$ & $[-0.1464, -0.0239]$ & 9 & -0.1114 to -0.0515 \\
Fixed quality & BYOL & $+0.0097$ & $[-0.0034, 0.0218]$ & 15 & 0.0046 to 0.0155 \\
Fixed quality & Strict ECAPA & $+0.0059$ & $[-0.0064, 0.0181]$ & 15 & 0.0030 to 0.0077 \\
\bottomrule\end{tabular}
\end{supptab}

The nearest and reassigned donors had the same mean development SingMOS by construction. The input cosine fell from 0.8559 to 0.7222 under reassignment, yet the nearest-minus-reassigned differences after adaptation were $-0.0198$ SingMOS and $+0.0030$ BYOL. The strict ECAPA change was $+0.0142$ $[-0.0020, 0.0312]$. All 360 cells passed the strict gate. All three intervals include zero.

The two fixed donors had the lowest mean input cosine but outscored the nearest start by 0.0839 SingMOS points on average. Fifteen of 24 recipients gained, and the mean advantage persisted when we omitted any one of the five inputs. The fixed policy changes donor frequencies, so its advantage applies to these two specific models.

\begin{supptab}\centering\small
\caption{The selection signal and the output scores. Key gives target--donor BYOL before training. Dev is the donor's E200 development SingMOS. The last three columns score the adapted target on the five validation recordings.}
\label{tab:retrieval-absolute}
\setlength{\tabcolsep}{6pt}
\begin{tabular}{@{}lrrrrrr@{}}\toprule
Policy & Donors & Key & Dev & SingMOS & BYOL & ECAPA\\\midrule
Nearest & 20 & 0.8559 & 3.7020 & 3.4166 & 0.6436 & 0.4430 \\
Reassigned & 20 & 0.7222 & 3.7020 & 3.4364 & 0.6406 & 0.4288 \\
Fixed quality & 2 & 0.6627 & 4.0081 & 3.5006 & 0.6340 & 0.4371 \\
\bottomrule\end{tabular}\end{supptab}

We also paired these starts to the existing generic outputs for the same targets, support, seed (831101), successful update count and performances. Applying Eq.~(\ref{eq:decomposition}) gives $+0.3039$ for M minus G, composed of $+0.3236$ for R minus G and $-0.0198$ for M minus R, up to rounding. This check reuses the N experiment.

This panel changes the candidate pool, recipients and input songs jointly.

\clearpage
\section{Fixed donors and the first updates}\label{a-budget}
After observing the performance of the two fixed donors, we compared the same 24 targets and five source performances with each target's existing native models. This post hoc comparison reuses all earlier outputs. It holds the target, reference and input performance fixed. The short starts have one training seed each. Each native output is counted once.

\begin{supptab}\centering\small
\caption{Changes relative to each native comparator. Q is SingMOS and S is BYOL. Both counts targets where both scores increased.}
\setlength{\tabcolsep}{4.5pt}
\begin{tabular}{@{}lrrrrrr@{}}\toprule
Contrast & Q mean & Q median & Q up & S mean & S up & Both\\\midrule
Nearest vs E200 & $-0.1238$ & $-0.1849$ & 5 & $+0.0194$ & 12 & 2 \\
Reassigned vs E200 & $-0.1040$ & $-0.1513$ & 8 & $+0.0163$ & 13 & 7 \\
Fixed quality vs E200 & $-0.0398$ & $-0.0822$ & 8 & $+0.0097$ & 12 & 4 \\
Fixed quality vs chosen & $-0.1374$ & $-0.1849$ & 6 & $-0.0070$ & 13 & 3 \\
\bottomrule\end{tabular}\label{tab:context-extra}
\end{supptab}

The fixed policy used one donor per block, chosen from this library. Its mean quality score fell 0.0398 points below E200 (conditional interval for short minus native $[-0.1331,0.0644]$). One large gain pulled the mean toward zero. Only eight recipients exceeded E200 on predicted quality and four improved on both scores. Against the individually selected native checkpoints the mean quality deficit grew to 0.1374 points.

\subsection{Does the pairing matter most in the first updates?}
\label{sec:early}
A donor can start closer to the reference, gain more during adaptation, or both. To distinguish these possibilities we scored the frozen E200 donor against the target reference before training (E0). For a matched policy M and an exchange policy R, we compare the advantage at update $u$, $D_u=Y_{\rm M}(u)-Y_{\rm R}(u)$, with its change $D_u-D_0$. A positive $D_u$ can coexist with a declining advantage. We also compare M with the eligible donor that had the highest mean development SingMOS (F).

\paragraph{Epochs and updates.}
Panel A follows the 24 targets in the preceding 47-candidate experiment. Its first comparison at E5 spans 10, 15 or 20 successful generator and discriminator update pairs. Panel B adds 32 targets. Within each block, we restricted eligibility to the six E200 donors with highest development quality, then retrieved the nearest by BYOL. B uses exactly 5, 10 and 40 update pairs (U5, U10, U40). The designated endpoint is U10. In Tables~\ref{tab:early} and~\ref{tab:exchange}, $I/Q$ gives the eligible identity and quality counts. Both panels use three ten-second excerpts per recipient and the same five input recordings. Each reassignment preserves the frequency of each selected donor.

\begin{supptab}\centering
\caption{Early comparisons in A and B. Intervals use 20,000 recipient resamples within blocks, conditional on the assignments and five recordings. We report 97.5\% intervals for each of the two designated ECAPA contrasts per panel and show quality at the same width.}
\label{tab:early}
\small\setlength{\tabcolsep}{4pt}
\begin{tabular}{@{}lllrr@{}}\toprule
Budget & Contrast & $I/Q$ & ECAPA & SingMOS\\\midrule
A E5 & M $-$ R &24/24& $+.0172\ [-.0090,.0432]$ & $+.004\ [-.071,.080]$\\
& M $-$ F &24/24& $+.0117\ [-.0118,.0338]$ & $-.078\ [-.119,-.036]$\\
B U10 & M $-$ R &31/32& $+.0051\ [-.0145,.0249]$ & $-.020\ [-.078,.036]$\\
& M $-$ F &31/32& $+.0010\ [-.0155,.0182]$ & $+.007\ [-.036,.048]$\\
\bottomrule\end{tabular}
\end{supptab}

The nearest donor exceeded F on ECAPA for 17 of 24 targets in A, but only three improved on both scores. In B the joint count was 12 of 31. N70 had insufficient reference energy for strict ECAPA. F retained its exact ties with M. The M minus R identity difference in A was 0.0172 at E5, 0.0155 at E10, 0.0209 at E15 and 0.0142 at E20. In B the difference decreased by 0.0166 from U10 to U40. A simultaneous change of recipients, shortlist and training clock prevents interpreting A versus B as the effect of pool size.

\clearpage
\section{Within-bank and outside assignments}\label{a-swap}
Panel C keeps the 31 recipients from B with eligible references so we can vary the shortlist at fixed update counts. Panel E adds 39 singers from outside A and B, bringing the total to 70 (36 in one recorded block and 34 in the other). We used the low-energy references of N65 and N70 only in sensitivity analyses.

We took the nearest of all 47 non-self candidates in each block. R exchanges the donors in pairs and three-person cycles with no unchanged assignments or self matches. F takes the best eligible donor on development quality in the same block. The new runs used the same 30 seconds, fresh optimizers, seed 831103 and paired U5, U10 and U40 stops. Identical target and donor conditions share the same run. Only M and R have the same donor distribution.

\begin{supptab}\centering
\caption{Five-update results. C and E form the internal CE panel. X tests separate recipients outside the bank. Point estimates average the paired recordings within recipient first. Intervals condition on the input songs.}
\label{tab:exchange}
\small\setlength{\tabcolsep}{3.9pt}
\begin{tabular}{@{}lllrr@{}}\toprule
Sample & Contrast & $I/Q$ & ECAPA [95\%] & SingMOS [95\%]\\\midrule
C & M $-$ R &31/31&$+.0104\ [-.0104,.0306]$&$+.0150\ [-.0186,.0463]$\\
E & M $-$ R &39/39&$+.0127\ [-.0045,.0297]$&$+.0294\ [-.0010,.0580]$\\
CE & M $-$ R &70/70&$+.0117\ [-.0015,.0249]$&$+.0230\ [.0006,.0444]$\\
CE & M $-$ F &70/70&$+.0075\ [-.0092,.0241]$&$-.1546\ [-.1895,-.1203]$\\\midrule
X & M $-$ R &40/41&$+.0305\ [.0046,.0598]$&$+.0334\ [-.0060,.0738]$\\
X & M $-$ F &40/41&$+.0145\ [-.0134,.0457]$&$-.2157\ [-.2714,-.1622]$\\
\bottomrule\end{tabular}
\end{supptab}

Within CE we gave the two blocks equal weight, preserving panel membership and the number of recipients per block. For M versus R, 20,000 bootstrap draws resampled the 34 whole exchanges within panel and block. M versus F resampled recipients within strata. Both analyses condition on the observed donors.

At U5, 38 of 70 recipients gained on ECAPA over R, including 21 who also gained on SingMOS. Against F the counts were 39 and six. For the 31 recipients in C, expanding the search from the six highest-scoring donors to all 47 changed ECAPA by $+.0068$ $[-.0128,.0251]$ and SingMOS by $-.1558$ $[-.2124,-.1002]$. Section~\ref{a-screen} compares both searches with using the top donor directly.

\subsection{Recipients outside the donor bank}
\label{sec:outside}
We next evaluated 41 singers outside the 96-donor library. All 41 also have native trajectories in the separate study of checkpoint retention. We excluded recordings linked to evaluation songs or reference separation jobs and required three distinct ten-second excerpts per singer. Only these excerpts entered the retrieval key. The scoring reference stayed separate.

M searches all 96 donors by BYOL cosine. The closest donor determines the block for both alternatives, so the comparison concerns choices within the retrieved block. R exchanges donors in 19 pairs and one three-person cycle. F takes the block's highest-scoring donor on development recordings. Four singers absent from both rosters supplied two English and two Korean performances, one also used in CE. X uses the same seed and update definition as CE at U5 and U10. We estimated effects separately for X, weighting recipients equally and resampling whole exchanges within the retrieved blocks.

At U5, 23 of 40 X recipients improved on ECAPA over R and 17 improved on both endpoints. Only two improved on both over F. The fixed quality leader started with a large quality advantage and retained much of it after five updates. Section~\ref{app:addmatching} identifies the data for C, E and X.

\clearpage
\section{Early changes and exchange sensitivity}\label{a-dyn}
\begin{suppfig}\centering
\includegraphics[width=0.91\linewidth]{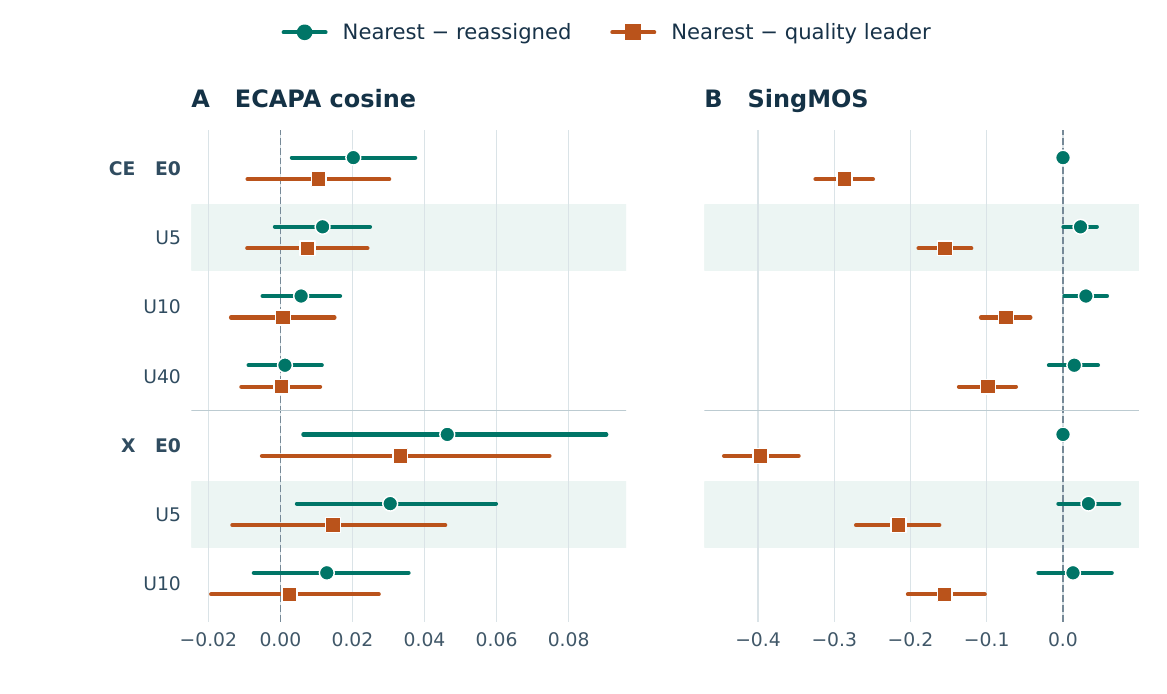}
\caption{Differences at each observed budget. Dots compare nearest assignment with exchanging those donors. Squares compare it with a quality leader. Lines are 95\% intervals conditional on recordings. Shading marks U5. At E0 the full quality contrast against exchange is zero by construction. CE and X have different donor pools, recipients and input sets.}
\label{fig:pairing-time}
\end{suppfig}

We specified the recording sensitivity analysis after observing the within-bank results and before seeing outcomes for the outside singers. We resampled source performers with replacement, using the same draw for every target and retaining the recipient or exchange sampling within each panel.

At U10 within the bank, the interval for the $Q$ difference of $+0.0301$ between M and R widened from $[0.0018,0.0577]$ with fixed recordings to $[-0.0017,0.0640]$. For the 40 eligible outside recipients, the ECAPA advantage of M over R at U5 had an interval of $[0.0025,0.0618]$. Removing the exchange partner of X10, whose reference failed the energy criterion, restored donor balance. The estimate was then 0.0280 $[-0.000013,0.05916]$.

On 21 other recordings, searching all 47 eligible donors improved ECAPA by 0.0153 $[0.0041,0.0266]$ relative to six random candidates across 94 targets before adaptation. For X, drawing equally from the two blocks raised expected cosine from 0.3440 with six candidates to 0.3746 with 96. The paired changes were $+0.0306$ $[0.0115,0.0494]$ in cosine and $-0.0018$ $[-0.0541,0.0497]$ in $Q$.

\clearpage
\section{Matching after screening on quality}\label{a-screen}
The 31 recipients in panel C also took part in the screened search in panel B (Section~\ref{a-budget}). The comparison below keeps the recipients, five performances, training excerpts, seed and update counts fixed. We first ranked the 47 eligible E200 models in each recipient's block by mean development SingMOS-Pro. The screened rule retrieves the nearest voice by BYOL cosine among the top six. We compare it with search over all 47 and with taking the highest-ranked eligible donor directly.

\begin{suppfig}
\includegraphics[width=\linewidth]{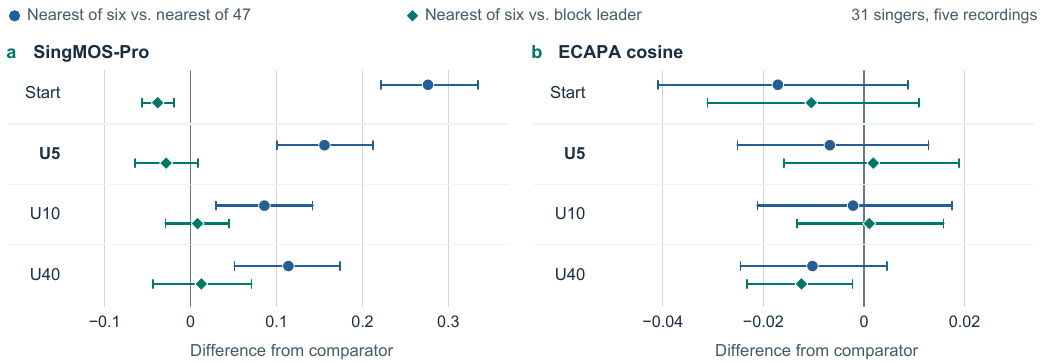}
\caption{Screened matching minus each alternative. The starting point uses the donor before any adaptation. U5, U10 and U40 count successful generator and discriminator update pairs. Horizontal bars show pointwise 95\% intervals conditional on the five recordings.}
\label{fig:screen-leader}
\end{suppfig}

\begin{supptab}
\caption{Paired results for the same 31 recipients. Up counts strictly positive recipient means. The four ties between the screened rule and the leader retain the same donor.}
\label{tab:screen-leader}
\setlength{\tabcolsep}{4pt}
\begin{tabular}{@{}llrrrr@{}}\toprule
Stop & Comparator & $\Delta Q$ [95\%] & Up & $\Delta$ECAPA [95\%] & Up\\\midrule
Start & Nearest of 47 & $+.2762\ [+.2213,+.3344]$ & 28 & $-.0171\ [-.0409,+.0088]$ & 11\\
Start & Block leader & $-.0383\ [-.0569,-.0193]$ & 12 & $-.0105\ [-.0311,+.0109]$ & 11\\\midrule
U5 & Nearest of 47 & $+.1558\ [+.1002,+.2124]$ & 26 & $-.0068\ [-.0251,+.0128]$ & 11\\
U5 & Block leader & $-.0285\ [-.0650,+.0084]$ & 11 & $+.0018\ [-.0159,+.0189]$ & 15\\\midrule
U10 & Nearest of 47 & $+.0859\ [+.0298,+.1420]$ & 21 & $-.0022\ [-.0212,+.0174]$ & 14\\
U10 & Block leader & $+.0080\ [-.0291,+.0447]$ & 18 & $+.0010\ [-.0133,+.0158]$ & 16\\\midrule
U40 & Nearest of 47 & $+.1138\ [+.0511,+.1739]$ & 23 & $-.0103\ [-.0246,+.0046]$ & 9\\
U40 & Block leader & $+.0124\ [-.0439,+.0709]$ & 12 & $-.0124\ [-.0233,-.0023]$ & 12\\\bottomrule
\end{tabular}
\end{supptab}

\paragraph{Estimation.}
We averaged the five paired differences for each recipient and weighted the two block means equally. We drew 20,000 recipient samples with replacement within blocks of 16 and 15, keeping all conditions together. The direct comparison with the leader is exploratory. The intervals use the paired differences for that comparison and carry no adjustment for multiple outcomes or stops.

\paragraph{Screening versus using the leader.}
At U5, screening raised $Q$ for 26 recipients relative to unrestricted retrieval but for only 11 relative to the leader. Restricting the pool changes both its size and its quality distribution. Mean ECAPA scores for the screened donor and the leader were close at U5 and U10, with the leader ahead at U40. All three rules take the recipient's block as given.

\clearpage
\section{Reference-conditioned conversion and runtime}\label{app:t24}
We paired the same 40-second performances and 30 seconds of reference singing across systems. We averaged the two seeded results per method and used each native E200 output once. SoulX outscored M and E200 on $Q$ for 23 of 24 singers in each comparison. Leaving out one query at a time gave a mean SoulX advantage over M of 0.2837 to 0.4356.

\begin{supptab}\centering
\caption{Absolute scores for the T-series systems. The first four columns use all 24 targets on four queries. The final two use the 22 targets and three queries jointly covered by strict ECAPA across all six systems. The active-window measurement is a secondary diagnostic.}
\label{tab:service-check}
\small\setlength{\tabcolsep}{4pt}
\begin{tabular}{@{}lrrrrrr@{}}\toprule
&\multicolumn{4}{c}{24 targets, 4 songs}&\multicolumn{2}{c}{22 targets, 3 songs}\\
\cmidrule(lr){2-5}\cmidrule(lr){6-7}
System & SingMOS & BYOL & Active ECAPA & VPA50 & Strict ECAPA & BYOL\\
\midrule
Generic & 3.1599 & 0.7815 & 0.4641 & 0.7763 & 0.4726 & 0.7868 \\
Reassigned & 3.2801 & 0.7800 & 0.4960 & 0.7793 & 0.5014 & 0.7880 \\
Fixed quality & 3.2913 & 0.7854 & 0.5162 & 0.7722 & 0.5262 & 0.7959 \\
Nearest & 3.2787 & 0.7926 & 0.5152 & 0.7771 & 0.5256 & 0.7996 \\
Native E200 & 3.3981 & 0.7783 & 0.5566 & 0.7731 & 0.5585 & 0.7852 \\
SoulX & 3.6585 & 0.7929 & 0.5449 & 0.7725 & 0.5373 & 0.7992 \\
\bottomrule\end{tabular}\end{supptab}

Strict ECAPA coverage required every four-second window to clear the energy floor. Two references and one Mandarin input accounted for much of the missingness. On the common set of 22 targets and three queries, SoulX minus M was $+0.0117$ in ECAPA $[-0.0115,0.0368]$ and $-0.0004$ in BYOL.

For a sensitivity check, we kept 794 strict scores and recovered 214 of the 1,008 distinct outputs using active windows. The 1,056 policy rows include 48 repeats. We required at least two windows lasting one second or more, RMS of at least 0.001 and coverage of half the recording. We normalized the duration-weighted mean of the unit vectors. On all 24 targets, M exceeded R by 0.0191 in ECAPA $[0.0030,0.0346]$ and changed $Q$ by $-0.0014$.

\begin{supptab}\centering
\caption{Recorded conversion time in seconds on L4 and spectral ratios in dB. IQR gives the first and third quartiles. Shared covers 8--11.5 kHz and Full covers 8--24 kHz. The denominator is energy between 0.2 and 8 kHz. A dash marks bandwidth unavailable in the native recording.}
\label{tab:runtime-review}
\small\setlength{\tabcolsep}{4pt}
\begin{tabular}{@{}llrrrrr@{}}\toprule
System & Native & Timed & Median & IQR & Shared & Full \\\midrule
Generic & 48 kHz & 192/192 & 1.22 & 1.21--1.23 & -22.48 & -21.68 \\
Reassigned & 48 kHz & 192/192 & 1.23 & 1.22--1.24 & -20.69 & -19.91 \\
Fixed quality & 48 kHz & 192/192 & 1.23 & 1.22--1.24 & -21.53 & -20.63 \\
Nearest & 48 kHz & 192/192 & 1.23 & 1.22--1.25 & -20.87 & -20.03 \\
Native E200 & 48 kHz & 96/96 & 1.23 & 1.22--1.24 & -21.47 & -20.73 \\
SoulX & 24 kHz & 191/192 & 24.32 & 24.22--24.48 & -20.60 & -- \\
\bottomrule\end{tabular}
\end{supptab}

We timed 191 SoulX conversions at 30 steps in FP16 at 24 kHz. One conversion lacked a timing record. RVC ran in FP32 at 48 kHz. The timers excluded startup, delivery and the one-time target fit, whose cost per conversion depends on how often the model is reused.

All systems were exported at 44.1 kHz. SoulX has a native Nyquist frequency of 12 kHz. Energy above that limit cannot establish a difference in singing fidelity. We used 50-ms Hann windows, a 25-ms hop and RMS of at least 0.001, normalizing to the energy in 0.2--8 kHz. The quality predictors received 16-kHz audio.

\clearpage
\section{Paired rankings under changes of comparator}\label{a-contrast}
\begin{suppfig}\centering
\includegraphics[width=0.77\linewidth]{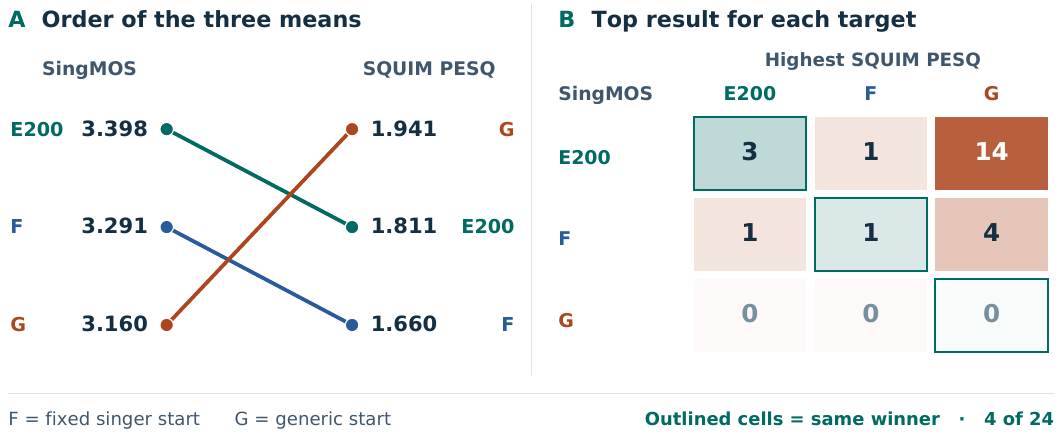}
\caption{Two rankings of the same outputs. The left panel orders the three grand means. Height denotes rank, with the score printed beside it. Each line follows one model type. In the right panel the row identifies the largest mean $Q$ for a target and the column identifies its largest mean $P$. Each target enters one cell.}
\label{fig:rank}
\end{suppfig}

The most frequent disagreement placed E200 first by $Q$ and G first by $P$ (14 targets). The predictors chose the same winner for 4 of 24 target means and 23 of 96 individual conversions. These rankings concern F, G and E200. Section~\ref{a-nativeanchor} uses the nearest start for a separate set of recipients.

Each draw resamples twelve targets within each block, keeping the two predictions paired. We average over the same four performances and training seeds for each target. The donor assignments and the frequencies defining $A_t$ stay fixed. We used 20,000 PCG64 draws with seed 831201.

\begin{supptab}\centering\small
\caption{Joint directions of the quality differences. In every sign pair SingMOS is first and estimated PESQ second. The left counts singers. The right counts resampled means. Equals denotes a tie on at least one outcome. No resampled mean was tied. Single uses one continuous clip. All rows use 24 targets.}
\label{tab:joint}
\setlength{\tabcolsep}{3.6pt}
\begin{tabular}{@{}lrrrrrrrrr@{}}\toprule
& \multicolumn{5}{c}{Individual targets} & \multicolumn{4}{c}{Mean over resampled targets}\\
\cmidrule(lr){2-6}\cmidrule(lr){7-10}
Contrast & $++$ & $+-$ & $-+$ & $--$ & $=$ & $++$ & $+-$ & $-+$ & $--$\\\midrule
\multicolumn{10}{@{}l}{\emph{Initialization}}\\
F minus G & 3 & 18 & 0 & 3 & 0 & 0 & 20,000 & 0 & 0 \\
M minus G & 2 & 15 & 0 & 7 & 0 & 0 & 20,000 & 0 & 0 \\
Body & 3 & 16 & 0 & 5 & 0 & 0 & 20,000 & 0 & 0 \\
Speaker row & 9 & 5 & 5 & 5 & 0 & 13,549 & 5,459 & 791 & 201 \\
Single, F minus G & 2 & 20 & 0 & 2 & 0 & 0 & 20,000 & 0 & 0 \\
\midrule
\multicolumn{10}{@{}l}{\emph{Change of baseline}}\\
F minus E200 & 2 & 4 & 3 & 15 & 0 & 0 & 21 & 0 & 19,979 \\
M minus E200 & 3 & 4 & 2 & 15 & 0 & 0 & 13 & 0 & 19,987 \\
E200 minus G & 5 & 18 & 0 & 1 & 0 & 8 & 19,992 & 0 & 0 \\
SoulX minus E200 & 23 & 0 & 1 & 0 & 0 & 20,000 & 0 & 0 & 0 \\
\midrule
\multicolumn{10}{@{}l}{\emph{Assignment}}\\
M minus $A$ & 7 & 6 & 3 & 8 & 0 & 3,538 & 6,256 & 2,494 & 7,712 \\
M minus F & 7 & 2 & 4 & 8 & 3 & 4,161 & 1,329 & 7,792 & 6,718 \\
Requery & 4 & 2 & 1 & 5 & 12 & 1,964 & 3,155 & 1,168 & 13,713 \\
\bottomrule\end{tabular}\end{supptab}

F gained $Q$ and lost $P$ against G in all 20,000 draws. Against E200, F lost on both measures in 19,979 draws. For M against the frequency-preserving expectation, the counts spread across all four quadrants. The rankings for assignment were more sensitive to which recipients entered a draw than the rankings for initialization.

\clearpage
\section{Rankings across targets and recordings}\label{a-nativeanchor}
\begin{supptab}\centering\small
\caption{Paired changes on 75 targets and 13 source performers. Full selects the native epoch on 20 development recordings. The final columns count singers for whom both quality predictions strictly increased or both strictly decreased.}
\label{tab:extension75}
\setlength{\tabcolsep}{4.0pt}
\begin{tabular}{@{}lrrrr@{}}\toprule
Comparison & $\Delta Q$ [95\% interval] & $\Delta P$ [95\% interval] & Both up & Both down\\\midrule
H minus G & $+0.2316$ $[0.1297,0.3305]$ & $-0.3762$ $[-0.4582,-0.3113]$ & 2 & 7 \\
H minus E200 & $-0.1469$ $[-0.2023,-0.0968]$ & $-0.0976$ $[-0.1502,-0.0470]$ & 13 & 44 \\
G minus E200 & $-0.3784$ $[-0.4846,-0.2750]$ & $+0.2786$ $[0.2134,0.3559]$ & 4 & 8 \\
H minus Full & $-0.2324$ $[-0.2869,-0.1826]$ & $-0.1569$ $[-0.2181,-0.1007]$ & 6 & 53 \\
Full minus E200 & $+0.0856$ $[0.0678,0.1040]$ & $+0.0593$ $[0.0345,0.0868]$ & 48 & 5 \\
\bottomrule\end{tabular}
\end{supptab}

The 75 recipients (38 female, 37 male) exclude the 21 members of T from the original bank. All 6,300 outputs from the two short starts, two seeds and 21 recordings met the secondary scoring rule. The intervals use 12,000 draws over recipients within blocks and source performers. The native conditions use the same waveforms as the corresponding subset in the checkpoint study.

\begin{supptab}\centering\small
\caption{Mean ECAPA cosine under the nearest assignment minus reassignment. U counts actual update pairs. A dash denotes a budget outside the experiment. The two cohorts used different queries and candidate sets.}
\label{tab:decay}
\setlength{\tabcolsep}{6pt}
\begin{tabular}{@{}llrrrr@{}}\toprule
Cohort & Candidate pool & E0 & U5 & U10 & U40\\\midrule
CE & 47 within block & $+0.0202$ & $+0.0117$ & $+0.0057$ & $+0.0012$\\
X & 96 in bank & $+0.0463$ & $+0.0305$ & $+0.0129$ & \textemdash\\
\bottomrule\end{tabular}
\end{supptab}

In the 75-singer panel, H (nearest donor) versus G (generic start) raised $Q$ and lowered $P$ for 63 singers under one seed and 61 under the other. Leaving out one source performer at a time gave mean changes of 0.200--0.260 in $Q$ and $-0.391$ to $-0.361$ in $P$. The mean $Q$ difference on the four English inputs was $-0.0012$, with different songs in each language group.

\begin{suppfig}\centering
\includegraphics[width=0.7\linewidth]{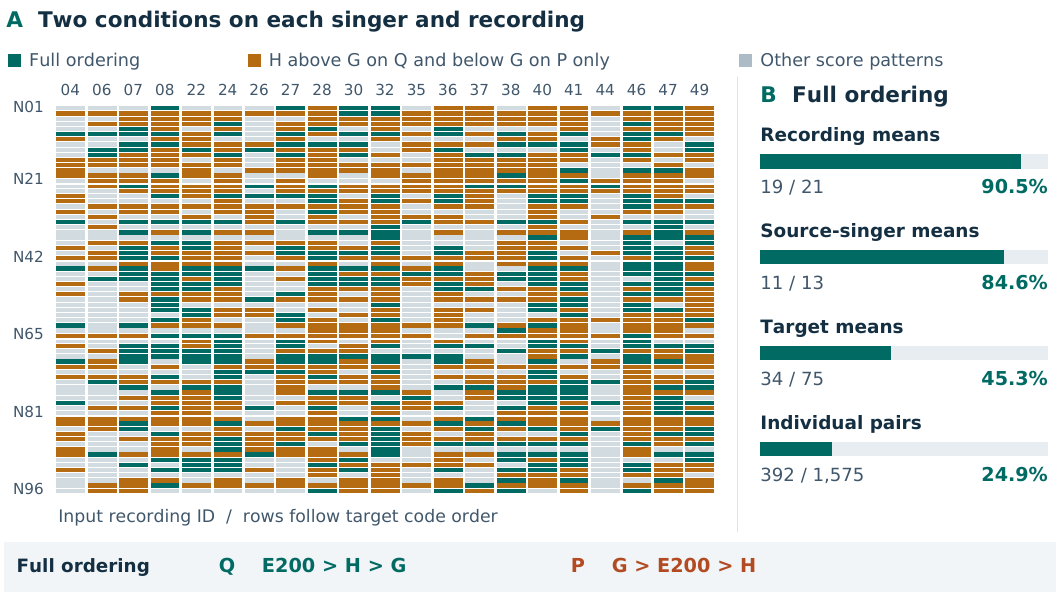}
\caption{The unit of comparison changes the apparent consistency. Panel A contains every target--recording pair. Teal and amber together count the 1,090 pairs with higher $Q$ and lower $P$ for H than G. Teal alone counts the complete ordering. Panel B averages scores within each indicated unit before testing both rankings.}
\label{fig:rankunit}
\end{suppfig}

In 698 pairs, H outscored G on $Q$ and trailed it on $P$, but E200 occupied a different rank from the one in Fig.~\ref{fig:rankunit}. The twelve donors served between one and sixteen recipients each. Giving each donor's recipient mean equal weight yielded H-minus-G differences of $+0.1751$ on $Q$ and $-0.4407$ on $P$, with eleven donor groups showing the same pattern. Omitting one group at a time without reassigning its recipients gave ranges of $+0.1916$ to $+0.2445$ and $-0.3950$ to $-0.3592$.

The same singers and recordings recur across cells. We evaluated the full ordering separately on individual pairs and on means by recording, source performer and target singer.

\clearpage
\section{Recording-level reversals and filter effects}\label{a-filter-grid}
On Q35, averaging over singers gave the full ordering from Fig.~\ref{fig:rankunit} ($Q_{\mathrm{E200}}>Q_{\mathrm H}>Q_{\mathrm G}$ and $P_{\mathrm G}>P_{\mathrm{E200}}>P_{\mathrm H}$). Only four of the 75 singers showed that ordering individually. Relative to E200, H and G scored 0.078 and 0.148 points lower on $Q$. On $P$, H scored 0.092 lower and G scored 0.044 higher. The largest count on any recording was 30 of 75, on Q46.

\begin{suppfig}
\centering\includegraphics[width=\textwidth]{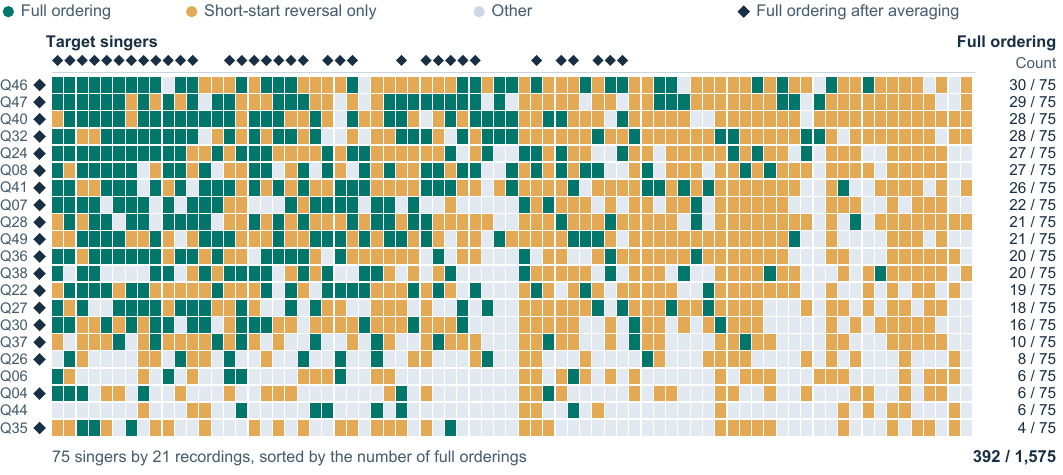}
\caption{Rankings for each singer and recording. Green cells satisfy both three-model rankings. Amber cells have the reversal between the short runs with E200 in a different position. Diamonds mark rows or columns whose average scores satisfy the complete ranking. Rows and columns are sorted separately by the number of green cells.}
\label{fig:orders}
\end{suppfig}

Fig.~\ref{fig:orders} also shows where the short runs reversed rank regardless of E200's position. H scored higher on $Q$ and lower on $P$ than G in 1,090 pairs. Comparing the development-selected native checkpoint with E200 gave the same sign pattern in 368 pairs. The rates differed by 45.8 percentage points $[32.1,57.7]$ in 12,000 crossed resamples.

\paragraph{Low-pass filtering by cohort.}
We applied the same 3-kHz low-pass filter to the controlled outputs and to conversions of two other performances from the duration study, restoring each file's original level. Table~\ref{tab:filter} separates the two sets before pooling them.

\begin{supptab}
\centering\small
\caption{Response to the same 3-kHz low-pass filter. Changes are filtered minus original, counting distinct central windows.}
\label{tab:filter}
\setlength{\tabcolsep}{4.3pt}
\begin{tabular}{@{}lrrr@{}}\toprule
Output set & Files & $\Delta Q$ & $\Delta P$\\\midrule
Controlled matrix &648& $-.0860$ & $-.1675$\\
Duration experiment &288& $+.3423$ & $-.3039$\\
Combined &936& $+.0458$ & $-.2095$\\\bottomrule
\end{tabular}
\end{supptab}

The increase in $Q$ in the smaller duration study outweighed the decrease in T, whereas $P$ fell in both sets. The cohorts differ in performances, models and training histories. Filtering can remove both vocal detail and artifacts in the same band.

\clearpage
\section{Waveform duration and context}\label{a-signal}
\begin{supptab}\centering\small
\caption{Effects of the measurement procedure. Entries are differences of target means. The first row retains the original full-file procedures. All other rows present the same samples to both networks. Resampling and level checks use the central interval.}
\label{tab:context}
\setlength{\tabcolsep}{6pt}
\begin{tabular}{@{}lrrrr@{}}\toprule
&\multicolumn{2}{c}{M minus G}&\multicolumn{2}{c}{F minus G}\\
\cmidrule(lr){2-3}\cmidrule(l){4-5}
Input to the two predictors & $\Delta Q$ & $\Delta P$ & $\Delta Q$ & $\Delta P$\\\midrule
Original procedures & $+0.1188$ & $-0.2721$ & $+0.1314$ & $-0.2815$ \\
Three adjacent 10 s windows & $+0.1414$ & $-0.2658$ & $+0.1575$ & $-0.2499$ \\
Central 10 s & $+0.1066$ & $-0.3110$ & $+0.1181$ & $-0.3023$ \\
Central 4, 4, 2 s & $+0.0251$ & $-0.2994$ & $+0.0638$ & $-0.2789$ \\
TorchAudio resampling & $+0.1093$ & $-0.3087$ & $+0.1196$ & $-0.3016$ \\
Common K-weighted level & $+0.1066$ & $-0.3110$ & $+0.1181$ & $-0.3023$ \\
\bottomrule\end{tabular}
\end{supptab}

\begin{suppfig}\centering
\includegraphics[width=.92\linewidth]{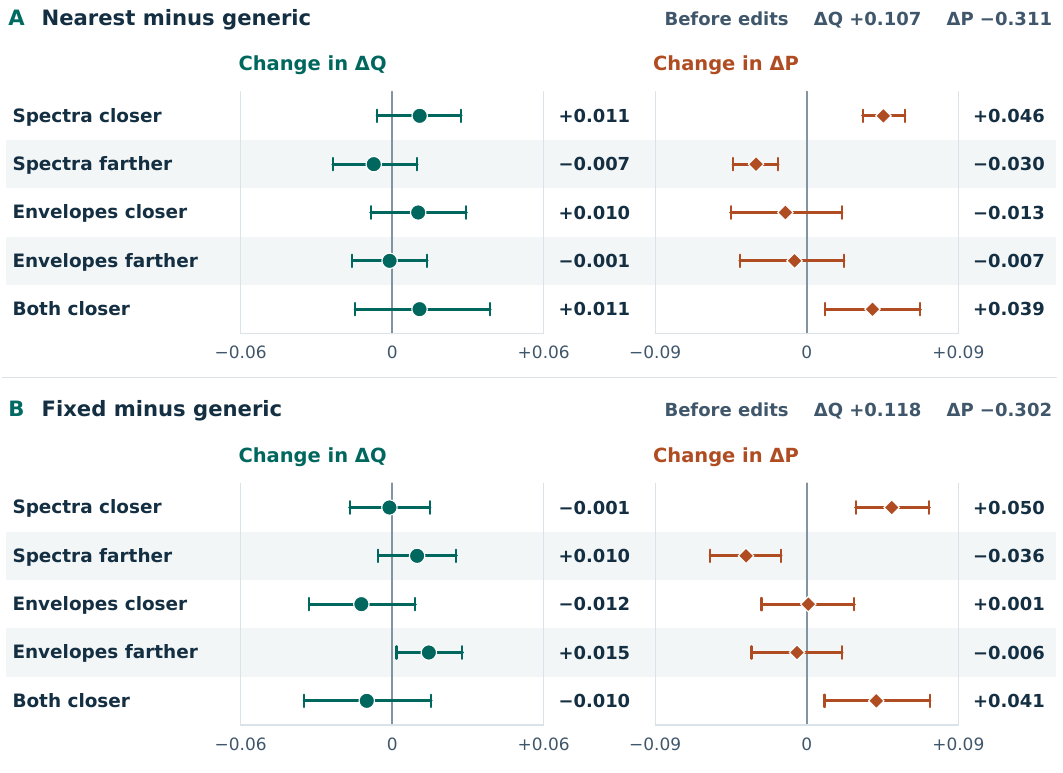}
\caption{Sensitivity of the quality contrasts to paired edits. Dots and diamonds mark mean changes in the two gaps. Bars are 95\% target intervals. A positive change in $\Delta P$ narrows the original disadvantage of the singer start. The interventions use information from both files.}
\label{fig:pairededits}
\end{suppfig}

The central time span runs from second 15 to second 25. The split condition covers that span in consecutive windows of 4, 4 and 2 seconds. The two adjacent windows cover seconds 5--15 and 25--35. For the two singer starts, 384 labeled pairs reduced to 360 distinct comparisons.

\clearpage
\section{Acoustic measurements within the passband}\label{a-inband}
For the 24 singers in T we measured the central ten seconds (15--25) of each 40-second conversion on the same 16-kHz waveform that both predictors received. This excludes frequencies above 8 kHz in the original exports. Section~\ref{app:readouts} describes the separate 18-band intervention.

\begin{suppfig}
\includegraphics[width=\linewidth]{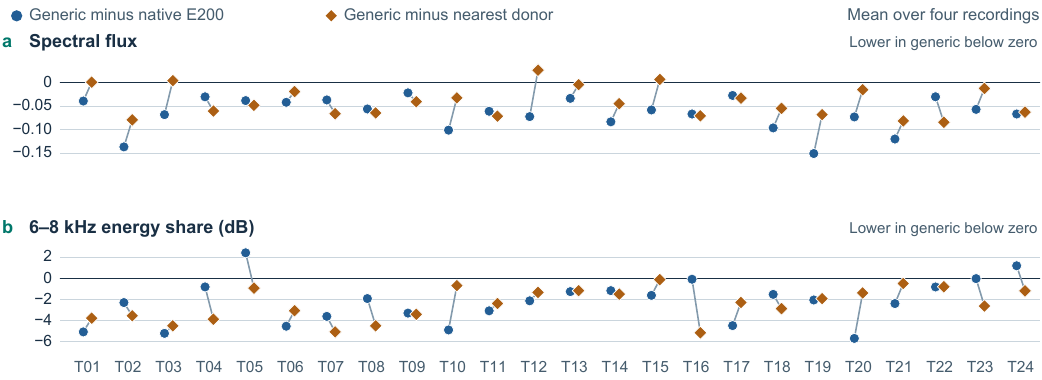}
\caption{Differences for each singer on the four common recordings. G uses generic weights, M uses the nearest donor from the six-candidate experiment, and E200 uses each singer's full training set. Each segment connects two comparisons with the same generic output.}
\label{fig:inband}
\end{suppfig}

\begin{supptab}
\caption{Generic adaptation minus the indicated model. The two count columns give the number of decreases among 24 singers and among 96 singer--recording pairs. Q1--Q4 identify input performances.}
\label{tab:inband}
\setlength{\tabcolsep}{3.0pt}
\begin{tabular}{@{}llrrrrrrr@{}}\toprule
Measure & Model & Mean [95\%] & /24 & /96 & Q1 & Q2 & Q3 & Q4\\\midrule
Spectral flux & E200 & $-0.0651\ [-0.0796,-0.0522]$ & 24 & 93 & $-0.0554$ & $-0.0599$ & $-0.0774$ & $-0.0677$\\
Spectral flux & M & $-0.0406\ [-0.0530,-0.0279]$ & 20 & 80 & $-0.0443$ & $-0.0303$ & $-0.0456$ & $-0.0420$\\\midrule
4--6 kHz (dB) & E200 & $-1.28\ [-1.96,-0.58]$ & 17 & 67 & $-2.31$ & $-0.13$ & $-0.44$ & $-2.24$\\
4--6 kHz (dB) & M & $-2.04\ [-2.60,-1.48]$ & 22 & 75 & $-2.77$ & $-1.18$ & $-1.34$ & $-2.88$\\\midrule
6--8 kHz (dB) & E200 & $-2.26\ [-3.06,-1.43]$ & 22 & 75 & $-2.30$ & $-0.57$ & $-1.88$ & $-4.28$\\
6--8 kHz (dB) & M & $-2.44\ [-3.05,-1.85]$ & 24 & 82 & $-2.22$ & $-1.56$ & $-2.07$ & $-3.89$\\\bottomrule
\end{tabular}
\end{supptab}

\paragraph{Spectral flux.}
We took a 1,024-point Fourier transform of 40-ms Hann-windowed frames at 20-ms intervals. We retained frames with RMS above both 0.001 and one tenth of the segment RMS. Each magnitude spectrum was normalized to unit Euclidean norm. Flux is the median Euclidean distance between successive retained spectra. It can change with articulation, pitch, aperiodic energy and the number of retained frames.

\paragraph{Band energy.}
We averaged power spectra across all frames, divided band power by total power, and took ten times the base-ten logarithm before computing differences. The 4--6 kHz band excludes 6 kHz. The 6--8 kHz band includes the Nyquist bin. Differences reflect both harmonic and aperiodic energy.

\paragraph{Aggregation.}
We averaged seeds within singer and recording for the short runs, counting each E200 output once, then averaged paired differences over four recordings and 24 singers. We chose the descriptors after observing the reversal. The descriptive pointwise 95\% intervals use 20,000 paired singer resamples with the recordings held fixed.

\clearpage
\section{Paired perturbations across both studies}\label{app:signal}
\paragraph{Shared diagnostic set.}
We combined the 648 T outputs with 288 distinct conversions from the companion duration study. The latter cover 16 recipients, two English inputs and three seeds under three conditions at 40 updates. The conditions use the original donor at 30 seconds and a within-block replacement at 30 and 900 seconds. We added the six unconverted input vocals and 24 independent T references. All 966 files had scores under each central-window condition. The 20-second references use seconds 5--15. The 30 controls differ in recording conditions and carry no known quality label.

\begin{suppfig}\centering
\includegraphics[width=\linewidth]{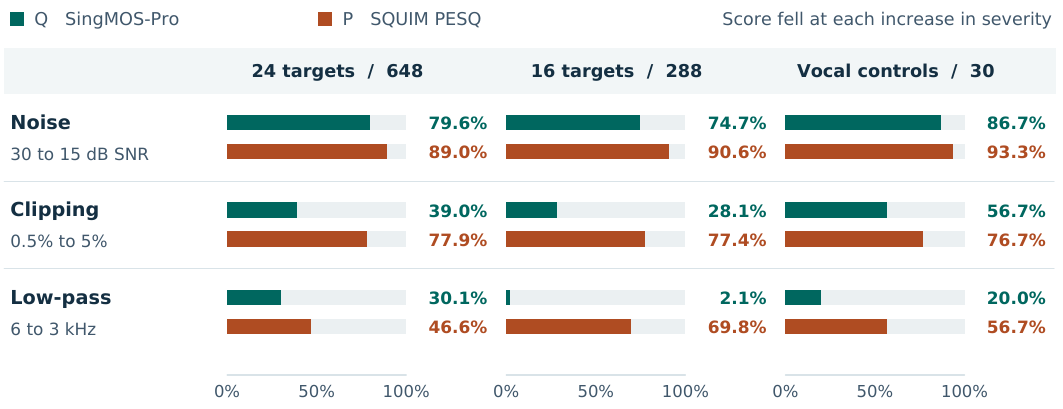}
\caption{Fraction of files with two strict decreases, first from the unmodified segment to a mild change and then from mild to strong. Count each distinct file once. The companion panel has two different source performances and a different conversion recipe. The comparison across panels is descriptive.}
\label{fig:corruptions}
\end{suppfig}

\paragraph{Perturbations.}
We added white Gaussian noise at 30 and 15 dB signal-to-noise ratio, using a common noise realization for each query. Symmetric clipping used the 99.5th and 95th percentiles of absolute amplitude. Sixth-order Butterworth low-pass filters at 6 and 3 kHz ran forward and backward. We restored RMS after each transformation. Separate floating-point gain checks used $\pm6$ dB without clipping. For the 936 converted vocals, the larger of the two 95th percentiles of absolute score changes under gain was 0.0028 for $Q$ and below 0.0001 for $P$.

\paragraph{Response to increasing severity.}
Table~\ref{tab:filter} gives the mean response to the 3-kHz cutoff. Fig.~\ref{fig:corruptions} asks how often a file's score fell at both steps, first at 6 kHz and again at 3 kHz. For $Q$, this sequence was rare in the duration study. For $P$, it occurred more often there than in T.

\clearpage
\section{Signal edits and content checks}\label{app:readouts}
\paragraph{Pairwise spectral and temporal controls.}
For each file we normalized the overall level and estimated relative band powers by Welch averaging with a 1,024-sample Hann window, 512-sample hop and 2,048-point transform. The 18 bands had boundaries at 0, 125, 200, 300, 425, 600, 800, 1000, 1300, 1600, 2000, 2450, 2950, 3500, 4200, 5000, 5900, 6900 and 8000 Hz, including the Nyquist bin. We measured the RMS difference of the two vectors of band levels in dB.

To move spectra together, each side received half the gap toward the other, limited to 6 dB per band, through a centered 513-tap filter. The reverse condition inverted the signs of the corrections. We also computed local level relative to the file RMS on 80-ms windows every 20 ms with a $-50$ dB floor. We interpolated half-gap corrections in dB between frame centers with a 9 dB limit per side. The combined treatment matched envelopes after spectral correction. The edits can affect several cues simultaneously.

\paragraph{Further controls on the central ten seconds.}
We set RMS to $-23$ dBFS or gated K-weighted level to $-23$ in separate conditions. The latter used 400-ms frames every 100 ms, an absolute gate at $-70$ and a relative gate 10 dB below the surviving mean energy level. Both normalizations preserved the M-minus-G estimates to four decimal places.

Boosting the component above 4 kHz by 6 dB gave $+0.1028$ on $Q$ and $-0.2627$ on $P$. Attenuating it by 6 dB gave $+0.1359$ and $-0.3105$. We then tested quiet passages separately, changing gain from 0.1 to 1 as local 20-ms levels went from 25 to 15 dB below file RMS. Restoring overall RMS after this edit left gaps of $+0.1693$ and $-0.4013$. The direction survived changes in high-frequency energy and low-level detail.

\paragraph{Sensitivity to the chosen edit.}
For M minus G, bringing the spectra closer changed $Q$ by $+0.0109$ and moving them apart changed it by $-0.0073$. Applying both edits left gaps of $+0.1174$ in $Q$ and $-0.2720$ in $P$. Table~\ref{tab:wavecompareA} compares the spectral and envelope edits directly for both singer starts.

\paragraph{Prediction across recordings.}
For M minus G, the acoustic regression predicted changes in $Q$ better than the training-fold mean when we held out singers. When we held out performances, the mean predicted both $Q$ and $P$ more accurately. Table~\ref{tab:acpred} gives the held-out $R^2$ for all six contrasts.

\paragraph{Pitch, voicing and source similarity.}
On the original recordings, VPA50 changed by $+0.08$ percentage points for M minus G and $-0.41$ points for F minus G. Voicing error rose by 2.22 points for M and fell by 0.14 points for F. Both starts brought the conversion closer to the source singer in ECAPA cosine ($+0.0285$ and $+0.0290$, respectively), although G had the higher $P$.

\paragraph{Recognition sensitivity.}
We decoded seconds 5--35 of each output and its input with multilingual Whisper-small \cite{radford2023whisper}, fixing the input language and using greedy decoding. We normalized token edit distance by the longer sequence length. Among the 648 T outputs, 177 yielded fewer than four tokens, including 160 of 162 on Q2. Two reached the 128-token limit. In a post hoc check, omitting Q2 left M minus G at $+0.1125$ in $Q$ and $-0.3023$ in $P$. Requiring at least four tokens and no truncation on both sides retained 133 of 192 seed-level pairs and gave $+0.1100$ and $-0.3228$.

On those pairs, normalized edit distance changed by $+0.0288$ $[-0.021,0.079]$. The decoding failures and the use of a machine transcript as the reference limit what this tells us about lyric accuracy. The audio comparisons in Section~\ref{a-signal} retain all files.

\clearpage
\section{Held-out prediction and paired interventions}\label{app:acpred}
For each model pair we predicted the difference in $Q$ or $P$ from 17 acoustic differences.

The 17 inputs are paired changes in six level measures, six relative band powers, spectral centroid, flatness, flux, zero-crossing rate and periodicity. The level measures are RMS, gated K-weighted level, crest factor, the 90th to 10th percentile range of frame levels and two fractions of 20-ms frames. The fractions count RMS below 0.001 and below one tenth of the file RMS. We measured relative power in dB from 40-ms Hann windows at 20-ms intervals with a 1,024-point transform. Band edges in Hz were 0, 300, 1000, 2000, 4000, 6000 and 8000.
We standardized each input using the training fold's mean and standard deviation, flooring the latter at $10^{-5}$. We minimized mean squared error plus $0.1\lVert\beta\rVert_2^2$ with an unpenalized intercept. The 24 target folds held out one singer across all recordings. The four recording folds held out one performance across all targets.

\begin{supptab}\centering\small
\caption{Prediction of paired score changes. Entries are one minus the ratio of total held-out squared error to that of predicting each training fold's mean. Negative values indicate higher error than the mean predictor. Each column uses the same 96 observations per contrast.}
\label{tab:acpred}
\setlength{\tabcolsep}{7pt}
\begin{tabular}{@{}lrrrr@{}}\toprule
&\multicolumn{2}{c}{Hold out target}&\multicolumn{2}{c}{Hold out recording}\\
\cmidrule(lr){2-3}\cmidrule(l){4-5}
Contrast & $\Delta Q$ & $\Delta P$ & $\Delta Q$ & $\Delta P$\\\midrule
M minus G & $+0.284$ & $-0.003$ & $-0.094$ & $-0.659$ \\
F minus G & $-0.088$ & $-0.015$ & $-1.037$ & $-0.269$ \\
F minus M & $+0.034$ & $-0.141$ & $-0.532$ & $-0.863$ \\
M minus E200 & $+0.294$ & $-0.015$ & $-0.852$ & $+0.074$ \\
F minus E200 & $-0.077$ & $+0.014$ & $-0.629$ & $-0.113$ \\
G minus E200 & $+0.054$ & $+0.053$ & $-0.142$ & $-0.568$ \\
\bottomrule\end{tabular}
\end{supptab}

For a predictor $m$, we computed $K(m)$ by subtracting the score gap after envelope matching from the gap after spectral matching. Both estimates use the same files and recipient draws.

\begin{supptab}\centering\small
\caption{Change in the quality contrast under spectral matching relative to envelope matching. $M$ uses the nearest donor and F the fixed calibration winner. These comparisons share G, and F and M coincide for three targets.}
\label{tab:wavecompareA}
\setlength{\tabcolsep}{6pt}
\begin{tabular}{@{}lrr@{}}\toprule
Contrast & $K(Q)$ [95\% interval] & $K(P)$ [95\% interval]\\\midrule
Nearest minus generic & $+0.0006$ $[-0.0184,0.0198]$ & $+0.0582$ $[0.0269,0.0884]$ \\
Fixed minus generic & $+0.0111$ $[-0.0152,0.0371]$ & $+0.0495$ $[0.0222,0.0764]$ \\
\bottomrule\end{tabular}
\end{supptab}

\begin{supptab}\centering\small
\caption{Spectral matching relative to the original central window by input. Entries are edited minus original model differences. These changes use only one edit, unlike $K(m)$ above.}
\label{tab:specbyinput}
\setlength{\tabcolsep}{6pt}
\begin{tabular}{@{}llrrrr@{}}\toprule
& & \multicolumn{2}{c}{M minus G} & \multicolumn{2}{c}{F minus G}\\
\cmidrule(lr){3-4}\cmidrule(l){5-6}
Input & Language & Change in $\Delta Q$ & Change in $\Delta P$ & Change in $\Delta Q$ & Change in $\Delta P$\\\midrule
Q1 & English & $-0.0101$ & $+0.0696$ & $-0.0472$ & $+0.0243$ \\
Q2 & Japanese & $-0.0068$ & $-0.0162$ & $-0.0091$ & $-0.0091$ \\
Q3 & Mandarin & $+0.0012$ & $+0.0568$ & $-0.0066$ & $+0.0577$ \\
Q4 & Mandarin & $+0.0593$ & $+0.0717$ & $+0.0586$ & $+0.1289$ \\
\bottomrule\end{tabular}
\end{supptab}

Under both policies, spectral matching shifted the singer-minus-generic difference in $P$ downward on Q2 and upward on the other three recordings. The two edits also differ in scale. The 6 dB limit applies to each spectral band and the 9 dB limit to the local amplitude envelope.

\end{document}